\documentclass[letterpaper,twocolumn,10pt]{article}
\usepackage{usenix2019_v3}
\usepackage{xspace}
\usepackage{xurl}

\usepackage{epsfig,endnotes}
\usepackage[T1]{fontenc}
\usepackage[scaled=0.75]{beramono}
\usepackage{amsmath,amsthm}
\usepackage[ruled, noend, vlined]{algorithm2e}
\usepackage{listings}
\usepackage{xcolor}
\usepackage{colortbl}
\usepackage{balance}
\usepackage{graphicx}
\usepackage{stfloats}
\usepackage[font={small}]{subcaption}
\usepackage{wrapfig}
\usepackage[font={small},labelfont=bf]{caption}
\usepackage{booktabs}
\usepackage[export]{adjustbox}
\usepackage{datetime}
\usepackage{enumitem}
\usepackage{multirow}
\usepackage{siunitx}
\usepackage{pifont}
\usepackage{tikz}
\usetikzlibrary{tikzmark,calc,arrows.meta}
\usepackage{stackengine}
\usepackage[nameinlink]{cleveref}
\usepackage[title]{appendix}
\usepackage[compact]{titlesec}
\usepackage[english]{babel}

\graphicspath{{./}{figure/}}

\definecolor{codeblue}{rgb}{0,0,1}
\definecolor{codegreen}{rgb}{0,0.6,0}
\definecolor{codegray}{rgb}{0.5,0.5,0.5}
\definecolor{codepurple}{rgb}{0.58,0,0.82}
\definecolor{backcolour}{rgb}{0.95,0.95,0.92}
\definecolor{nocolor}{rgb}{1,1,1}
\definecolor{red}{rgb}{0.6,0,0} 
\definecolor{blue}{rgb}{0,0,0.6}
\definecolor{green}{rgb}{0,0.8,0}
\definecolor{cyan}{rgb}{0.0,0.6,0.6}
\definecolor{lightgray}{gray}{0.98}
\definecolor{lightblue}{rgb}{0.13, 0.67, 0.8}
\definecolor{lightorange}{RGB}{255,247,230}
\definecolor{codegreen}{rgb}{0,0.6,0}
\definecolor{codegray}{rgb}{0.5,0.5,0.5}
\definecolor{codepurple}{rgb}{0.58,0,0.82}
\definecolor{keywordcolor}{RGB}{94,20,64}
\definecolor{bluekeywords}{rgb}{0,0,1}
\definecolor{greencomments}{rgb}{0,0.5,0}
\definecolor{redstrings}{rgb}{0.64,0.08,0.08}
\definecolor{xmlcomments}{rgb}{0.5,0.5,0.5}
\definecolor{types}{rgb}{0.17,0.57,0.68}
\definecolor{KWColor}{RGB}{0,0,255}
\definecolor{AnnotationColor}{RGB}{0,137,180}
\definecolor{BlackColor}{RGB}{0,0,0}
\definecolor{CommentColor}{rgb}{0.12,0.38,0.18}
\definecolor{StringColor}{rgb}{0.06,0.10,0.98}
\definecolor{darkred}{rgb}{0.65,0,0}
\definecolor{lightgrey}{rgb}{0.8,0.8,0.8}
\definecolor{marmalade}{RGB}{193,101,18}
\definecolor{peach}{RGB}{250,217,193}
\definecolor{lime}{RGB}{220,237,193}

\DeclareMathAlphabet{\mathcal}{OMS}{cmsy}{m}{n}

\newcommand{\boldhdr}[1]{\vspace{0.05in}\noindent{\textbf{#1.}}}

\newcommand{\sys}{ePass\xspace}

\DeclareSIUnit{\operation}{op}
\definecolor{ngray}{RGB}{102,102,102}

\newcolumntype{R}[2]{%
  >{\adjustbox{angle=#1,lap=\width-(#2)}\bgroup}%
  l%
  <{\egroup}%
}

\definecolor{bg}{rgb}{0.95,0.95,0.95}

\addto\extrasenglish{%
}

\newcounter{magicrownumbers}

\newcommand{\papertitle}{ePass: Verifier-Cooperative Rewriting and Runtime Enforcement for eBPF Programs}
\date{}
\author{%
  \normalfont
  Yiming Xiang\textsuperscript{1}\quad
  Wanning He\textsuperscript{2}\quad
  Mehbubul Hasan Al-Quvi\textsuperscript{3}\quad
  Emmett Witchel\textsuperscript{1}\quad
  Peng Huang\textsuperscript{2}\\[0.5em]
  \small
  \textsuperscript{1}University of Texas at Austin\quad
  \textsuperscript{2}University of Michigan\quad
  \textsuperscript{3}Northeastern University%
}
\hypersetup{
  pdfauthor={Yiming Xiang, Wanning He, Mehbubul Hasan Al-Quvi, Emmett Witchel, Peng Huang},
  linkcolor=purple,
  citecolor=blue,
  urlcolor=blue,
}

\title{\parbox{0.60\textwidth}{\centering\papertitle}}
\hypersetup{pdftitle={\papertitle}}

\begin{document}
\maketitle
\pagestyle{plain}
\thispagestyle{plain}

\begin{abstract}
eBPF has
emerged as the de facto solution for kernel extensibility by combining dynamically
loaded programs with a static verifier that proves each program safe before
it runs. Yet the verifier's analysis is imprecise, and it rejects many valid
programs. Its decision also depends on the compiler and the kernel version, so a
working program can fail to load after a benign change to either. Static
verification also leaves safety gaps: some properties are inherently dynamic,
and a verifier bug lets an unsafe program run with kernel privilege.

We propose \emph{verifier-cooperative transformation}, which keeps the
verifier as the gatekeeper, rewrites a program's bytecode so that
the verifier accepts it without a source change, and adds run-time
enforcement where static reasoning is insufficient. We realize this approach in \sys, a
compiler library that lifts eBPF bytecode to a lightweight SSA-based IR,
applies modular passes that we model and prove correct in Lean~4, and uses the verifier's existing outputs as feedback.
By default, the loader links \sys and the kernel is unmodified. \sys can also
be built into the kernel, where an administrator forces passes on every
program that any loader submits. On Linux 6.12, \sys
repairs 182 of 317 falsely rejected programs without inserting checks, repairs
every complexity breakage of the \texttt{tracexec} tool that we reproduce, and
runs programs that use the BPF arena, a program-managed heap, on kernels
without it. Without inserting checks, \sys loads none of 191 buggy programs. \sys mitigates 28
known eBPF vulnerabilities, and its enforcement passes add 0.5\% on average to system-call and
file-system benchmarks with Falco's probe attached. \sys is available at
\url{https://github.com/OrderLab/ePass}.
\end{abstract}

\section{Introduction}
\label{sec:intro}
Operating systems are designed to perform well across a wide range of operating
conditions, so extensibility has long been seen~\cite{Nucleus1970CACM,
  HYDRA1974CACM,SFI1993SOSP,SPIN1995SOSP,VINO1996OSDI,libos} as a way to
safely provide application specialization. The OS kernel is the
ideal place to perform many tasks, yet its strict robustness requirements
make it slow to modify and risky to change.
An extension must be expressive enough to be useful and safe
enough to execute within a privileged context. eBPF has emerged
as the modern realization of extensibility. An eBPF program is loaded and
attached to a kernel hook at run time, and it runs only after a static verifier
proves that it is safe. This guarantee lets operators run extensions in
production kernels, and eBPF has gained wide adoption for
observability~\cite{cilium,bpftrace,DeepFlow2023SIGCOMM,AgentSight2025},
security~\cite{falco,deri2019combining,ahn2025swiftsweeper}, load
balancing~\cite{katran,Hermes2025SIGCOMM}, storage~\cite{XRP},
caching~\cite{bmc,CacheExt2025SOSP}, scheduling~\cite{Syrup2021SOSP,sched_ext}, and
more~\cite{Electrode,bpftime2025OSDI,HyperTurtle2025ATC,DINT2024NSDI,eTranNSDI2025}.

Writing a correct eBPF program is often easier than getting the verifier to
accept it. The verifier's analysis over-approximates a program's behavior, and
the verifier rejects any program that it cannot prove safe on all paths, so it
rejects many programs that are
safe~\cite{exoverifier,CGO53902,prevail,Untenable2023HotOS,brf,so1,so2,so3,so4,so5}.
A study of Cilium, Aya, and Katran found 72
commits that revise a safe program only because the verifier rejected
it~\cite{rex}. Developers work around these rejections
by hand. They split programs, add redundant guards, and insert
\texttt{volatile} and inline assembly to steer the compiler.

Whether the verifier accepts a program also depends on the compiler that produced the bytecode
and on the kernel version, so a change that looks benign can make a working
program fail to load. A source file that verifies when clang compiles it at
\texttt{-O2} can fail when GCC, or clang at another optimization level, compiles
it~\cite{gccbpf}. The tracing tool \texttt{tracexec} exceeded the
verifier's limit of one million processed instructions twice with unchanged
source, once after a kernel security backport and once after a compiler
upgrade~\cite{tracexec55,tracexec105}.

Static verification also cannot cover all of extension safety. Some
properties are inherently dynamic, such as the total execution time of a chain of
tail calls~\cite{cve-2024-47794} or the values that a helper returns, and the
verifier reasons about them only through abstract models of the kernel.
Nothing checks those models at run time, so safety rests on the verifier being
right. A verifier bug~\cite{BVF2024EuroSys,BPFEmbedding2024OSDI}, a kernel
change~\cite{calico1}, or a new helper or map type~\cite{bpftimeline} can
break these models~\cite{safebpf,huang2025sok,eBPFContainer2023}, and a program that
the verifier wrongly accepts then runs with kernel privilege.

We keep the verifier and lift each extension into a compiler intermediate
representation (IR) that is easier to analyze and transform than bytecode.
Passes rewrite the IR, and a code generator compiles it back to bytecode.
The kernel's verifier checks that bytecode and remains the only component
that decides whether a program runs. Rewriting helps because the verifier
often rejects a valid program for the way its bytecode is written, and it
accepts an equivalent program written differently. For example, some kernels
lose the bound of a value when the compiler spills it to the stack, and the
program verifies once the reload is replaced by the original value.

The same IR addresses other limits of eBPF, each with a set of passes. Passes
let programs that use the BPF arena~\cite{bpfarena}, a program-managed heap
added in Linux 6.9, run on kernels and in program types without it. The
verifier does not check arena memory, where a use-after-free silently corrupts
the program's own data~\cite{libarena}, and a pass can add a sanitizer to the
compiled bytecode. The verifier's own work is a cost that no
compiler minimizes today, and a pass can search for an equivalent program that
is cheaper to verify. Where static reasoning falls short, an administrator
can force enforcement passes in the kernel. Their checks take bounds from fixed
facts or the administrator's limits, never from the verifier's inference, so a
check stops a violation that the verifier missed.

We present \sys, a \emph{verifier-cooperative} transformation library that
compiles eBPF bytecode for the verifier of the kernel that will run it,
within the existing eBPF workflow and safety model. By default, the
loader links \sys and runs it on unmodified kernels. Two optional features
change the kernel. Built into the kernel's load path, the same library lets an
administrator's policy force passes on every program, and a 600-line extension lets the verifier accept checked hints.

\sys's IR is lightweight, SSA-based, and tailored to eBPF. It makes control
flow, data dependencies, and verifier-relevant semantics explicit, and it
abstracts away physical registers and stack layout, which \sys handles when it
compiles the IR back to bytecode. Each pass therefore implements one focused
transformation and stays compact; we write 33 passes, most under 350 lines of
code, and developers add a use case by writing passes, without modifying the
verifier. Passes that need the verifier's view take it from the verifier's
existing outputs: the error and register state in its log, and the number of
instructions it processed. User-space drivers feed these outputs back to the
passes to repair rejected programs and to minimize verification cost, without
any new kernel interface.

\sys validates the IR before compiling it. Because the verifier checks the
output, a bug in a pass or in \sys cannot make an unsafe program load,
although it can change what the program computes. Each pass therefore states a contract for the program's results: it
preserves them, adds a check that never fails but states a fact that the deployed verifier cannot
derive, narrows the inputs that the program accepts and
reports the narrowing, or stops a run that violates a stated property. We
model every pass in Lean~4 and prove that the model meets a specification of
its contract on every program and every input. The proofs do not cover the
Rust code, so we also test the contracts on real programs.

We evaluate \sys on Linux 6.12. Of 2,645 real
programs built with 15 compiler configurations, 317 are valid but
rejected. \sys repairs 182 of them without inserting any check
and 205 with checks. On a separate control set of 191 buggy
programs~\cite{bpfix}, the check-free repairs load none, and the repair loop
loads 19, each behind an inserted check. Without a source change, \sys repairs the two documented complexity breakages
of the \texttt{tracexec} tool that we reproduce, and it runs arena programs on
a kernel without the arena. With its enforcement passes forced, it mitigates 28 eBPF CVEs
disclosed from 2020 to 2026. Finally, runtime checks that the verifier can
prove cost nothing, because the verifier removes them. With Falco's
339-program eBPF probe attached, the remaining checks add 0.5\% on average to
lmbench and PostMark.

This paper makes four contributions:
\begin{itemize}[itemsep=1pt, topsep=2pt, partopsep=2pt, leftmargin=*]
	\item We propose \emph{verifier-cooperative transformation}: guided by
	      the verifier's feedback, a compiler rewrites an extension's bytecode
	      into a form that the verifier proves safe and inserts runtime checks
	      where static reasoning falls short, and the verifier
	      checks the result. By default, the kernel is unmodified; an
	      administrator can force the checks in the kernel.

	\item We build \sys, a compiler library with an SSA IR tailored to eBPF, 33
	      passes that each state a contract for the program's results, and
	      feedback loops driven by the verifier's existing outputs. We prove
	      in Lean~4 that a model of every pass meets its specification.

	\item We show on thousands of real eBPF programs that \sys repairs false
	      rejections and complexity breakages without a source change, runs
	      arena programs on kernels without the arena, and cuts the verifier's
	      work on the most expensive programs by a median of 4.6$\times$.

	\item We show that the same IR enforces safety at run time. Because
	      its checks do not depend on the verifier's reasoning, \sys
	      mitigates 28 known CVEs when its enforcement passes are forced in
	      the kernel, and its heap sanitizer
	      detects every injected heap error in compiled arena programs.
\end{itemize}

\sys is available at \url{https://github.com/OrderLab/ePass}.

\section{Background and Motivation}
\label{sec:background}

\begin{figure}[t]
	\centering
	\includegraphics[width=2.4in]{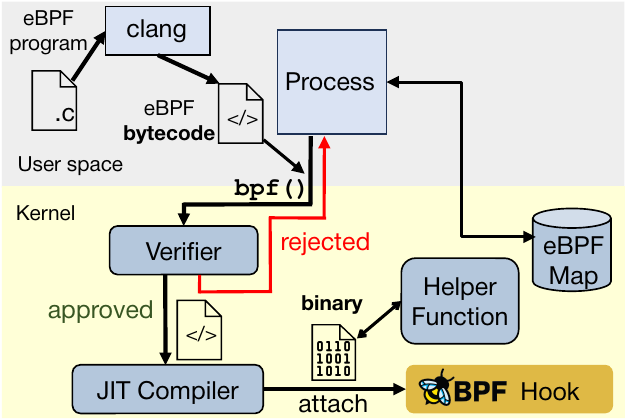}
	\caption{eBPF workflow.}
	\label{fig:ebpf-workflow}
\end{figure}

The safety of the eBPF ecosystem is ensured by its static verifier.
\autoref{fig:ebpf-workflow} shows the current eBPF workflow.

The verifier symbolically executes an eBPF program, tracks its register types
and value ranges, enforces that all pointers have known provenance,
that every memory access is provably in bounds, that all loops are bounded,
and that the instruction count is below a global limit. It also checks that calls to
helpers use arguments consistent with their declared types and that error paths
are handled in ways that keep pointer states well-typed. This static checking
determines whether a program is acceptable to load. It does not, by itself,
enforce every dynamic property during execution or guarantee that a later
transformation preserves source-level intent. These distinctions matter for our
design. While static verification is effective at rejecting a broad class of
errors before a program runs, its fundamental limits still constrain both
programmability and the scope of enforceable safety properties. This motivates
a design in which a compiler transforms programs for the deployed verifier and
learns from the verifier's own outputs, as we show in~\autoref{sec:overview}
and~\autoref{subsec:case_studies}.

There are a number of efforts to improve eBPF programmability
and safety. The most direct approach is to patch and extend the verifier by
fixing bugs, improving static
analysis to reduce false rejection and false acceptance~\cite{prevail,BPFEmbedding2024OSDI,Verifier2023CAV,BCF2025SOSP,priya2025beeplcorrectbycompilationkernelextensions,vep}. However, they are insufficient to keep up with the verifier
complexity and growing use cases~\cite{Untenable2023HotOS}.

Another direction is to augment static verification with runtime enforcement.
Recent projects~\cite{kflex,safebpf,Sanbox2023eBPF} have explored this
direction and shown the benefits. However, they only focus on specific use cases.
Systematic support for runtime checking is desirable.
Instrumenting checking code into eBPF programs is a promising approach to
achieve this goal. It allows fine-grained and flexible insertion of checks directly into the program.
An important design question
for such a solution is where and how to perform the instrumentation.

\emph{Pure user-space instrumentation} is the most straightforward option,
\emph{i.e.}, instrumenting an eBPF program before loading to the kernel, using
tools like LLVM. Merlin~\cite{merlinbpf} explores this approach for producing
optimized eBPF bytecode.
However, this option is not suitable for our goals. First, it transforms a
program once, before the verifier sees it, and never learns why the verifier
rejects the result or how much work verification takes; resolving incorrectly
rejected programs needs exactly this information. Second, current tools for
transforming eBPF bytecode are limited. General-purpose compilers such as LLVM
lack knowledge of advanced eBPF features, the eBPF Instruction Set Architecture
(ISA), and subtle verifier constraints, causing them to generate incorrect or
unoptimized eBPF bytecode, and they cannot transform the output of other
compilers, such as GCC or rustc.

\emph{Verifier-cooperative transformation} addresses these issues. A compiler
transforms bytecode, the deployed verifier checks the result, and the
verifier's outputs flow back to the compiler.
The compiler can then repair a rejection or reduce verification cost and try
again. The verifier needs no new interface, and the compiler can stay in user
space, where it is easier to debug.

Recent solutions SafeBPF~\cite{safebpf} and KFlex~\cite{kflex} explore
in-kernel instrumentation. SafeBPF uses direct \emph{binary rewriting} to instrument
Software Fault Isolation (SFI) checks to the eBPF binary after the JIT compiler.

KFlex introduces a new runtime to the eBPF ecosystem. It inserts loop
termination checks and SFI guards to an eBPF program. The termination checks
are instrumented at the bytecode level before the JIT compiler. For SFI, it modifies the
eBPF JIT compiler to implement hardware-specific (x86) address sanitization
logic. It uses the verifier's range analysis to omit instrumenting
SFI checks for certain heap accesses. Its loop termination checks require
additional supports from the JIT compiler as well as an external
watchdog process for periodically scanning stalled extensions.

Both solutions demonstrate the benefits of runtime checks but target isolated
use cases (dynamic loops and SFI). Their reliance on low-level, error-prone
instrumentation (\emph{e.g.}, manual register allocation, architecture-specific
code) complicates implementation. They use little of the verifier's
information and do not resolve verifier rejections: the target programs must
already pass the verifier, because the instrumentation happens after
verification.

\sys follows the verifier-cooperative design instead. It keeps the verifier
as the kernel-resident gatekeeper and runs its transformations in the loader by
default, using only the verifier's existing outputs as feedback. This lets
\sys respond to verifier rejections and insert runtime checks without changing
the kernel. The same library can also run inside the kernel's load path when
an administrator must enforce passes on every program
(\autoref{sec:overview}).

\section{\sys Overview}
\label{sec:overview}

\sys compiles eBPF bytecode for the verifier of the kernel that will run it.
It lifts each program into an SSA intermediate representation (IR), runs a
sequence of \emph{passes}, and generates new bytecode. The output is an
ordinary eBPF program: the unmodified verifier checks it like any other and
remains the only component that decides whether it runs. \sys thus neither
extends what eBPF can express nor weakens what the verifier checks. It changes
programs so that the deployed verifier accepts them, and it adds checks for
properties that the verifier does not establish.

\begin{figure}[t]
	\centering
	\definecolor{ovUser}{RGB}{238,238,238}
	\definecolor{ovKern}{RGB}{234,230,248}
	\definecolor{ovCore}{RGB}{224,240,214}
	\definecolor{ovLift}{RGB}{217,229,243}
	\definecolor{ovPass}{RGB}{198,229,180}
	\definecolor{ovGen}{RGB}{252,246,200}
	\definecolor{ovDrv}{RGB}{252,226,196}
	\definecolor{ovVer}{RGB}{214,226,243}
	\definecolor{ovEdge}{RGB}{90,90,90}
	\resizebox{\columnwidth}{!}{%
	\begin{tikzpicture}[
			font=\sffamily\footnotesize,
			region/.style={rounded corners=4pt, draw=ovEdge!60, line width=0.4pt},
			blk/.style={draw=ovEdge, rounded corners=2pt, align=center, inner sep=2pt, minimum height=0.36in, line width=0.5pt},
			chip/.style={draw=ovEdge!80, rounded corners=1.5pt, align=center, inner sep=1.5pt, minimum height=0.19in, minimum width=0.40in, font=\sffamily\scriptsize},
			sub/.style={font=\sffamily\scriptsize, text=black!75},
			arr/.style={-{latex}, line width=0.6pt, draw=black!80},
			fb/.style={-{latex}, line width=0.6pt, densely dotted, draw=black!80},
			lbl/.style={font=\sffamily\scriptsize, align=left, text=black!80},
		]
		\draw[region, fill=ovUser] (-0.45in,-0.40in) rectangle (3.40in,0.53in);
		\node[anchor=north west, font=\sffamily\footnotesize\bfseries] at (-0.41in,0.50in) {User space};
		\node[anchor=north west, sub] at (0.40in,0.49in) {loader (libbpf), the owner's passes};
		\draw[region, fill=ovKern] (-0.45in,-1.40in) rectangle (3.40in,-0.80in);
		\node[anchor=north west, font=\sffamily\footnotesize\bfseries] at (-0.41in,-0.83in) {Kernel};
		\node[blk, fill=white, minimum width=0.74in] (obj) at (-0.04in,-0.04in) {eBPF object\\[-1pt]{\scriptsize clang, GCC, rustc}};
		\draw[blk, fill=ovCore] (0.53in,-0.31in) rectangle (2.00in,0.27in);
		\node[font=\sffamily\footnotesize\bfseries] at (1.265in,0.15in) {\sys core};
		\node[chip, fill=ovLift] (lift) at (0.78in,-0.13in) {Lift};
		\node[chip, fill=ovPass] (pass) at (1.265in,-0.13in) {Passes};
		\node[chip, fill=ovGen]  (gen)  at (1.75in,-0.13in) {Codegen};
		\draw[-{latex}, line width=0.4pt] (lift) -- (pass);
		\draw[-{latex}, line width=0.4pt] (pass) -- (gen);
		\node[blk, fill=ovDrv, minimum width=0.92in] (drv) at (2.86in,-0.04in) {\textbf{Drivers}\\[-1pt]{\scriptsize repair, search}};
		\draw[arr] (obj.east) -- (0.53in,-0.04in);
		\draw[arr, {latex}-{latex}] (2.00in,-0.04in) -- (drv.west);
		\node[blk, fill=ovVer, minimum width=1.10in] (ver) at (1.05in,-1.10in) {\textbf{Verifier}\\[-1pt]{\scriptsize unmodified}};
		\node[blk, fill=white, minimum width=0.80in] (jit) at (2.70in,-1.10in) {JIT, run};
		\draw[arr] (ver) -- node[lbl, above] {accept} (jit);
		\draw[arr] (0.78in,-0.31in) -- node[lbl, left, pos=0.45] {\texttt{BPF\_PROG\_LOAD}:\\bytecode} (0.78in,-0.90in);
		\draw[fb] (1.35in,-0.90in) |- (2.60in,-0.62in) -- (2.60in,-0.31in);
		\node[lbl, above] at (1.98in,-0.62in) {accept/reject, error, insn count};
	\end{tikzpicture}}
	\caption{\sys workflow in its default deployment: the library runs in
		the loader, and the kernel is unmodified. Dotted: verifier feedback
		through existing interfaces.}
	\label{fig:overview}
\end{figure}
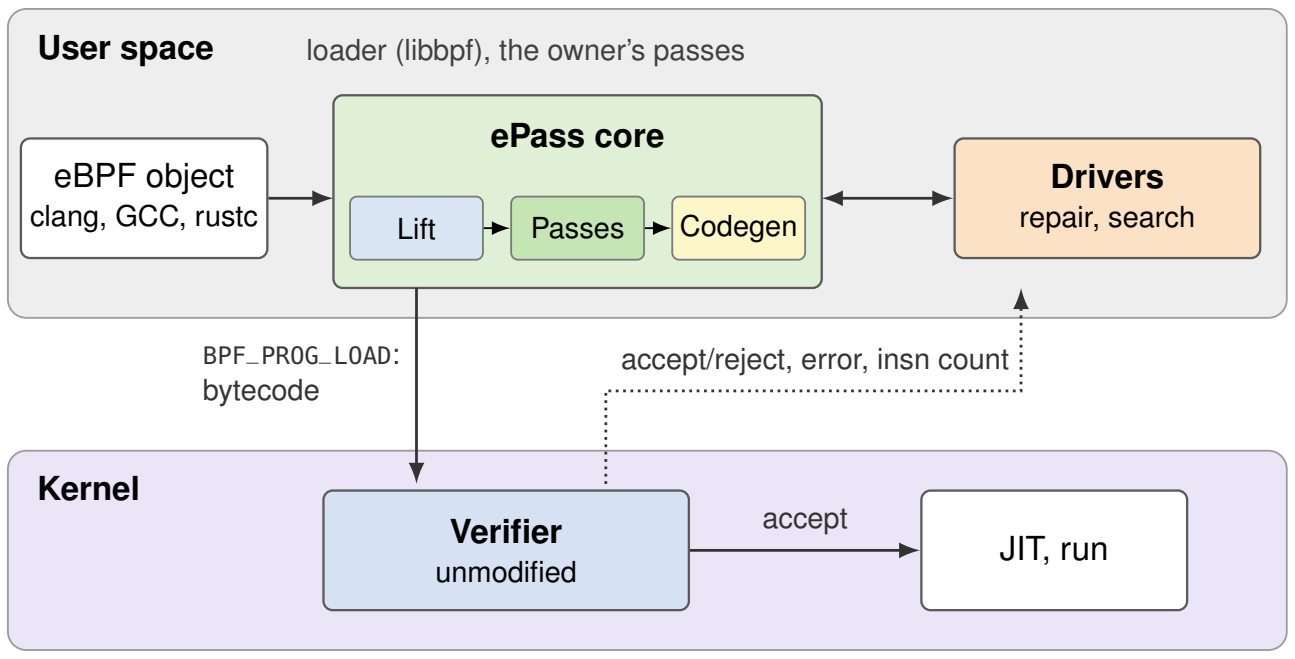

\boldhdr{Where \sys runs}
By default, the loader links \sys, compiles each program with the passes its
owner selects, and loads the result (\autoref{fig:overview}). This mode needs
neither kernel changes nor trust in \sys, because the kernel treats the output like any
program the loader could have produced. The same library can also be built into the kernel and run
before the verifier when an administrator
wants to force or deny passes for every program that any loader submits. Running in the kernel also lets the verifier accept checked
\emph{hints} that make verification cheaper (\autoref{subsec:hints}).

\boldhdr{Verifier feedback}
Some passes need to know why the verifier rejected a program or how much work
it did. \sys obtains this information only through interfaces the kernel
already provides: whether the load succeeded, the verifier log with its error
message and the register state at the failing instruction, and the number of
instructions the verifier processed. Two loops in user space use this
feedback. The \emph{repair loop} turns a rejection into a \emph{directive}
for a pass, such as ``bound the offset in operand 1 of instruction 37 by
1,023'', recompiles, and reloads; the \emph{search loop} tries
semantics-preserving rewrites and keeps those that lower the verifier's cost.
Neither loop needs kernel changes.

\boldhdr{Pass contracts}
A transformation that makes the verifier accept a program can also change the program's semantics.
Re-verification shows that the output is safe, not that
it computes what the developer intended. The use cases also need different
guarantees: an optimization must change nothing, a repair may add a check, and
an enforcement pass must stop some runs. Every \sys pass therefore states which
of four contracts it keeps, and the drivers report the contract of each change
they make:
\begin{itemize}[itemsep=1pt, topsep=2pt, partopsep=2pt, leftmargin=*]
	\item \textbf{Preserve (P)}: the output computes the same result as the
	      input on every input. Optimizations, re-encodings, and the arena
	      lowering are in this class.
	\item \textbf{Guard (G)}: the output adds a check that can never fail,
	      either by construction
	      or because the verifier proves it (\autoref{subsec:flexibility}).
	\item \textbf{Narrow (N)}: the output aborts on some inputs that the
	      original program handled, for example when a loop bound is lowered so
	      that the verifier can explore the loop. The driver reports every
	      narrowing to the user.
	\item \textbf{Enforce (E)}: the output behaves like the input until it
	      would violate a stated property, such as an access to freed heap
	      memory; the violating operation does not execute.
\end{itemize}
The contract tells a user what a pass can do to the program's results. The
default pipeline keeps contract P (\autoref{subsubsec:pass_design}), so any
other contract requires a request from the loader or an administrator's
policy. Each contract also determines how we check its passes
(\autoref{subsec:correctness}).
A pass stops an execution with \texttt{throw}, a virtual IR instruction that
releases the program's outstanding resources and returns a configured value
from the function that contains it. In the program's entry function, this ends
the run; in a callee, the caller continues with that value.

\section{Use Cases}
\label{subsec:case_studies}

This section presents five use cases. Each one is a set of passes, the
verifier feedback they use, and the contract they keep
(\autoref{tab:usecases}). The arena lowering, the repair of false
rejections, and the reduction of verification cost improve flexibility. They
let correct programs run where the kernel incorrectly rejects them.
The heap sanitizer and runtime enforcement improve safety by enforcing
properties that the verifier does not check.

\begin{table}[t]
	\footnotesize
	\centering
	\setlength{\tabcolsep}{3pt}
	\begin{tabular}{@{}>{\raggedright\arraybackslash}p{2cm}>{\raggedright\arraybackslash}p{4.1cm}>{\raggedright\arraybackslash}p{1.1cm}@{}}
		\toprule
		\textbf{Use case} & \textbf{Passes (contract)} & \textbf{Where} \\
		\midrule
		No arena (\S\ref{subsubsec:heap}) & \texttt{arena\_lower} (P)  & loader \\
		Heap safety (\S\ref{subsubsec:heap}) & \texttt{heap\_asan} (E)  & loader \\
		Rejections (\S\ref{subsubsec:repair}) & 8 re-encodings (P), \texttt{divmod\_range} (G), \texttt{clamp} (G/N) & loader \\
		Verification cost (\S\ref{subsubsec:cost}) & \texttt{forget}, \texttt{flip} (P); hints & loader; kernel \\
		Enforcement (\S\ref{subsubsec:dynamic_security}) & pointer, helper, and return checks, budget (E); stack sanitizer (testing)  & kernel; loader \\
		\bottomrule
	\end{tabular}
	\caption{Use cases: passes, their contracts (\autoref{sec:overview}), and
		where they run.}
	\label{tab:usecases}
\end{table}

\subsection{Flexible data structures}
\label{subsubsec:heap}

Schedulers and caches need pointer-based structures such as run queues, trees,
and lists~\cite{sched_ext,MisterPine2025UserDefinedScheduling,CacheExt2025SOSP}.
Because the verifier cannot follow pointers stored in memory, Linux 6.9
introduced the BPF \emph{arena}~\cite{bpfarena}, a sparse memory region shared
with user space in which a program dereferences pointers with ordinary loads
and stores. The arena keeps the kernel safe by confinement, but it leaves two
gaps: many deployed kernels cannot run arena programs, and nothing checks a
program's accesses inside its own arena.

\boldhdr{Arena programs without the arena}
Long-term kernels before 6.9, such as those of Ubuntu 24.04 and Debian 12,
have no arena, and even Linux 6.12 allows arena allocation only in sleepable
programs, which excludes XDP, tc, kprobe, and LSM programs. The
\texttt{arena\_lower} pass removes this restriction without kernel support.
The loader replaces the arena with an array map, and the pass turns each arena
pointer into an offset into that map and each dereference into
$\mathit{base} + (\mathit{offset} \mathbin{\&} \mathit{mask})$, an access that
the unmodified verifier proves to stay inside the map. The page-allocation
kfuncs become an allocator that the pass emits as eBPF instructions, and the
program's own object allocator runs unchanged on top of it, so the same source
runs on both backends. The lowering preserves the program's results.

\boldhdr{Checking the heap}
Arena memory is untyped, so a use-after-free or an overflow silently corrupts
the program's own state: a corrupted flow table bypasses a policy, and a
corrupted run queue stalls a scheduler. The arena library's
sanitizer~\cite{libarena} requires recompiling with LLVM~22 and only reports.
\texttt{heap\_asan} instead adds an address sanitizer to compiled bytecode. It
keeps a shadow byte for every 8-byte granule in a region of the arena, checks
the shadow before each arena access, and wraps the program's allocator so that
every object is surrounded by redzones and freed objects wait in a quarantine.
It thus detects overflows into redzones, accesses to freed objects, double and
invalid frees, and accesses to unallocated memory; the violating access does
not execute. Because the shadow lives in the arena, \texttt{heap\_asan}
composes with \texttt{arena\_lower}, which moves the heap and its shadow
together, so one sanitizer covers both backends. Like address sanitizers for
user-space code, \texttt{heap\_asan} targets testing and canary deployments
rather than always-on use.

\subsection{Verifier false rejections}
\label{subsubsec:repair}

The verifier has evolved together with clang at \texttt{-O2}. Bytecode from
other compilers, versions, or optimization levels is often rejected even when
the same source verifies with the reference compiler: GCC's maintainers note
that ``the verifier is very picky and rejects a great deal of compiled valid C
code''~\cite{gccbpf}. The kernel version matters too, because verifier
improvements reach only new kernels, so a program developed on a current kernel
can fail on the long-term kernel it is deployed to. Developers work around both
problems by hand, with \texttt{volatile}, inline assembly, and per-kernel
variants of the same program.

\sys repairs these rejections at three levels of cost. First, re-encoding
passes emit bytecode that the verifier tracks more precisely, without inserting
checks (contract P); for example, \texttt{stack\_promote} keeps a value out of
a stack slot through which some kernels lose its bound. Second,
\texttt{divmod\_range} adds a check of the bound on the result of a division or remainder by a
constant, a guard that can never fail (contract G). Third, the repair loop
turns the verifier's error into a bounds, size, or null check at the failing
instruction (\autoref{subsec:loops}).

\subsection{Verification cost optimization}
\label{subsubsec:cost}

The verifier explores a program path by path and gives up after processing one million
instructions, and its cost changes with the compiler and the kernel version.
The tracing tool \texttt{tracexec} illustrates the consequence: a security
backport to Linux 6.6.64~\cite{tracexec55} and the move to clang~20~\cite{tracexec105}
each pushed its unchanged program over the limit, and each time its author
restructured the code by hand.

\sys treats the verifier's cost as an objective that a compiler can minimize,
with the deployed kernel as the oracle. Two passes change the cost without
changing results (contract P). \texttt{forget} passes a value through an
identity that the verifier cannot see through, so that states differing only
in that value become equal and the verifier prunes one of them. \texttt{flip}
inverts a branch and swaps its successors, which changes the path that the
verifier explores first and therefore the paths it can prune later. The search
loop tries \texttt{forget} sites and flips and keeps a change only if the
program still verifies at a lower cost. Because each \texttt{forget} site names
an instruction and a register of the original program, the result can also be
shipped as hints on the unmodified program (\autoref{subsec:hints}).

\subsection{Runtime enforcement}
\label{subsubsec:dynamic_security}

The verifier reasons about a program through a complex symbolic execution in
the kernel, and errors in that reasoning have repeatedly let unsafe programs
run (\autoref{subsec:security}). Properties outside the verifier's scope also
cause vulnerabilities. For example, a long chain of tail calls can keep a CPU
busy indefinitely~\cite{cve-2024-47794}, and the verifier trusts every helper
function, yet 16.7\% of eBPF-related CVEs involve helper
functions~\cite{understandingsecurityebpf}. An administrator can therefore
force a set of enforcement passes in the kernel, where no loader can skip
them (\autoref{subsec:rules}). Fixing
each CVE in the kernel does not replace these checks. A check tests the
property itself rather than a known bug, so it is a last line of defense that
stops a violation whatever its cause, including a bug not yet found or
fixed in the deployed verifier, and a bug in a helper or another eBPF
component.

The \emph{pointer check} pass keeps
stack accesses within the frame and map-value accesses within the value size, and tests
nullable helper results before use. The \emph{helper validation} pass checks each
helper's arguments and results against its prototype, so a helper bug that
returns a value outside the documented range stops the program before the
value is used. The \emph{return range} pass
checks that the program returns a value its attach type allows. The
\emph{execution budget} pass stops an execution after a configured amount of
executed code, and its budget can be shared along a chain of tail calls. The
\emph{division check} pass stops a division whose divisor is zero. With Falco's
eBPF probe attached, these checks add 0.5\% on average to system-call and
file-system benchmarks (\autoref{subsec:overhead}).
For program owners, a \emph{stack sanitizer} complements \texttt{heap\_asan}
as a testing tool: it stops reads of stack bytes that no path has written.

\section{Design of \sys}
\label{sec:design}

We now describe the IR, the pass framework, the security model of the
enforcement passes, the feedback loops, and the kernel side of \sys. One principle
runs through the design: the verifier checks every program that \sys emits,
so a bug in a pass or in \sys cannot make an unsafe program load, although it
can change the program's semantics  (\autoref{subsec:correctness}).

\subsection{\sys Core}
\label{subsec:core}
\label{ecall}

Rewriting bytecode directly is brittle~\cite{binary_rewriter_comparison}.
Inserting one ALU instruction requires a free register on every path that
reaches it, a spill when none of the caller-saved registers is free, and
relocated jump offsets. \sys instead lifts each function into an SSA IR with
explicit def-use chains, unlimited virtual registers (VRs), basic blocks, and
$\varphi$ instructions, and generates bytecode back from it.

\begin{figure}[t]
	\centering
	\definecolor{ovUser}{RGB}{238,238,238}
	\definecolor{ovCore}{RGB}{224,240,214}
	\definecolor{ovLift}{RGB}{217,229,243}
	\definecolor{ovPass}{RGB}{198,229,180}
	\definecolor{ovGen}{RGB}{252,246,200}
	\definecolor{ovDrv}{RGB}{252,226,196}
	\definecolor{ovEdge}{RGB}{90,90,90}
	\definecolor{ovTick}{RGB}{40,140,60}
	\resizebox{\columnwidth}{!}{%
	\begin{tikzpicture}[x=1in, y=1in,
			font=\sffamily\footnotesize,
			region/.style={rounded corners=4pt, draw=ovEdge!60, line width=0.4pt},
			rlbl/.style={font=\sffamily\scriptsize\bfseries, inner sep=2pt},
			blk/.style={draw=ovEdge, rounded corners=2pt, align=center, inner sep=2pt, minimum height=0.32in, line width=0.5pt},
			chip/.style={draw=ovEdge!80, rounded corners=1.5pt, align=center, inner sep=1.5pt, minimum height=0.26in, minimum width=0.50in, fill=ovPass},
			arr/.style={-{latex}, line width=0.6pt, draw=black!80},
			lbl/.style={font=\sffamily\scriptsize, text=black!80},
			tick/.style={circle, draw=ovTick, line width=0.5pt, inner sep=0.6pt, text=ovTick, font=\scriptsize, fill=white},
		]
		\draw[region, fill=ovUser] (0,0.78) rectangle (2.38,1.38);
		\node[rlbl, anchor=north east] at (2.36,1.37) {Lift API};
		\node[blk, fill=white, minimum width=0.66in] (in) at (0.43,1.02) {eBPF\\[-2pt]bytecode};
		\node[blk, fill=ovLift, minimum width=0.58in] (lift) at (1.20,1.02) {Lifter};
		\node[blk, fill=ovDrv, minimum width=0.66in] (val) at (2.86,1.02) {IR\\[-2pt]validator};
		\draw[arr] (in) -- (lift);
		\draw[arr] (lift) -- node[lbl, above] {\sys IR} (val);
		\draw[region, fill=ovCore] (0,0.06) rectangle (3.25,0.68);
		\node[rlbl, anchor=north west] at (0.02,0.67) {Transform API};
		\node[chip] (p1) at (2.86,0.28) {Pass 1};
		\node[chip] (p2) at (1.96,0.28) {Pass 2};
		\node[font=\sffamily\footnotesize] (dots) at (1.30,0.28) {$\cdots$};
		\node[chip] (pn) at (0.55,0.28) {Pass $N$};
		\draw[arr] (val) -- (p1);
		\node[tick] at (3.06,0.56) {\ding{51}};
		\draw[arr] (p1) -- node[tick, above=1pt] {\ding{51}} (p2);
		\draw[arr] (p2) -- node[tick, above=1pt] {\ding{51}} (dots);
		\draw[arr] (dots) -- (pn);
		\draw[region, fill=ovUser] (0,-0.62) rectangle (3.25,-0.04);
		\node[rlbl, anchor=north east] at (3.23,-0.05) {Compile API};
		\node[blk, fill=ovGen, minimum width=0.95in] (gen) at (0.80,-0.36) {Code generator};
		\node[blk, fill=white, minimum width=0.66in] (out) at (2.00,-0.36) {eBPF\\[-2pt]bytecode};
		\draw[arr] (pn) -- (0.55,-0.20);
		\draw[arr] (gen) -- (out);
	\end{tikzpicture}}
	\caption{Architecture of the \sys core. Green ticks mark where the IR
		passes through the validator.}
	\label{fig:core}
\end{figure}
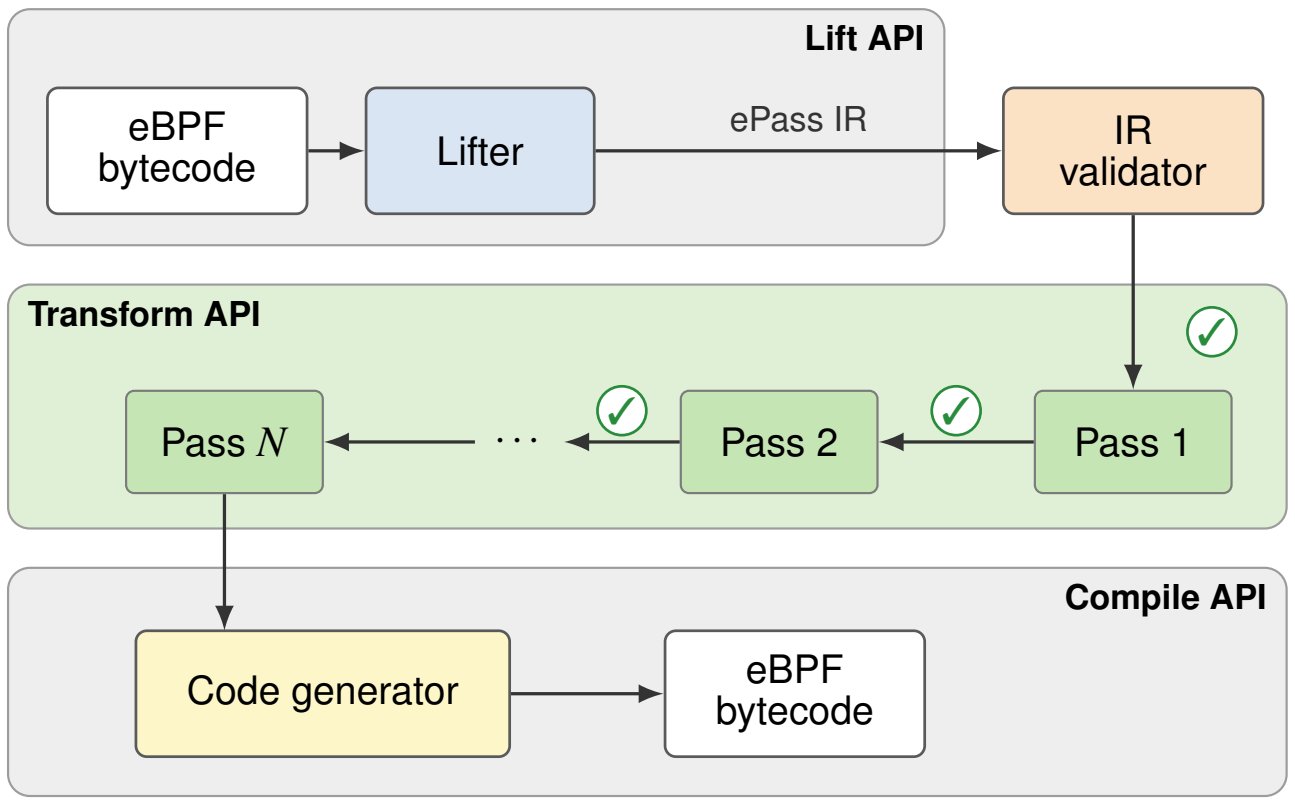

\begin{table*}[t]
  \footnotesize
  \centering
  \lstset{basicstyle=\footnotesize\ttfamily, columns=fullflexible,
          keepspaces=true, breaklines=true,
          morekeywords={fn,mut,self}, keywordstyle=\color{keywordcolor}\bfseries}
  \begin{tabular}{@{}lp{9.7cm}p{4.9cm}@{}}
    \toprule
    \textbf{Category} & \textbf{API} & \textbf{Description}\\
    \midrule
     \multirow{2}{*}{Instruction Building} & \lstinline!Builder::new(f: &mut Function, at: At) -> Builder! & Cursor at an insertion point. \\
     & \lstinline!fn slot_load(&mut self, slot: SlotId) -> Result<Value>! & Build a slot load at the cursor. \\
     \midrule
     \multirow{2}{*}{Instruction Update} & \lstinline!fn replace_all_uses(&mut self, def: InsnId, v: Value) -> Result<()>! & Replace all uses of a VR. \\
     & \lstinline!fn remove(&mut self, id: InsnId) -> Result<()>! & Remove an unused instruction. \\
     \midrule
     \multirow{2}{*}{CFG Editing} & \lstinline!fn split_edge(&mut self, from: BlockId, to: BlockId) -> Result<BlockId>! & Split an edge; relabel phi inputs. \\
     & \lstinline!fn successors(&self, b: BlockId) -> Result<Succs>! & Derived from the terminator. \\
     \midrule
     \multirow{2}{*}{Analyses} & \lstinline!Provenance::of(&self, v: Value) -> StackFact! & May \verb|v| point into the frame? \\
     & \lstinline!DomTree::dominates(&self, a: BlockId, b: BlockId) -> bool! & Does \verb|a| dominate \verb|b|? \\
     \midrule
     Frame Slots & \lstinline!fn add_slot(&mut self, s: FrameSlot) -> Result<SlotId>! & Allocate a typed frame slot. \\
    \bottomrule
  \end{tabular}
  \caption{\sys IR API examples (Rust). Unless noted, \texttt{self} is a
    \texttt{Function}; fallible calls return an error and never panic.}
  \label{tab:core_api}
  \vspace{-0.1in}
\end{table*}

\autoref{fig:core} shows the architecture of the \sys core, a library with
three entry points: \emph{lift} eBPF bytecode into the \sys IR,
\emph{transform} the IR with a sequence of passes, and \emph{compile} the IR
back into bytecode. The same library runs in the loader and inside the
kernel. Passes manipulate the IR only through its API, of which
\autoref{tab:core_api} shows a subset: a builder that inserts instructions at
a cursor, edits that keep def-use chains and the control-flow graph
consistent, analyses such as stack provenance and dominance, and private frame
slots. The core handles register allocation, frame layout, and the encoding
of the result, so a pass expresses only its transformation.

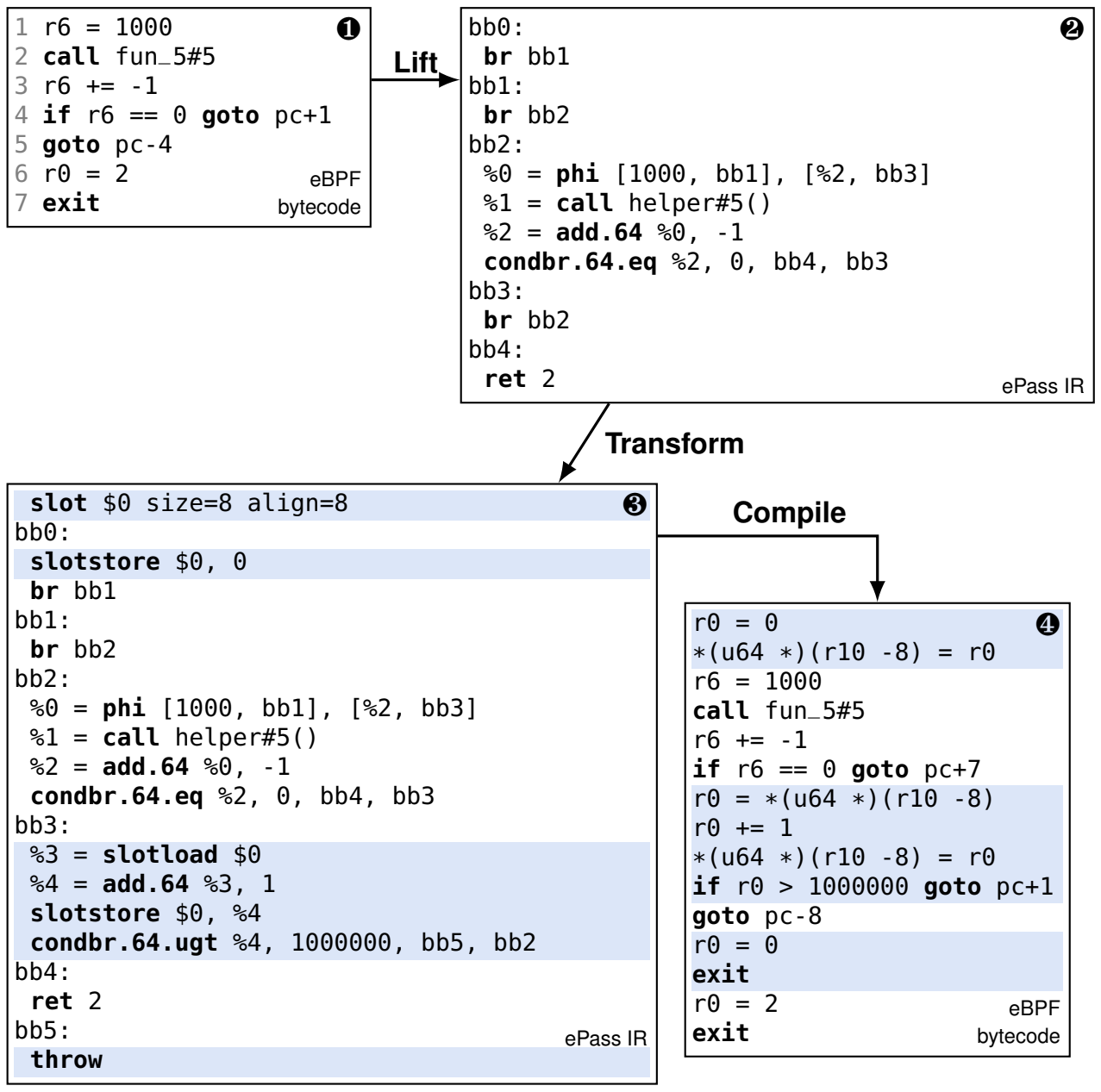
\begin{figure}[t]
	\centering
	\definecolor{hlblue}{RGB}{220,230,248}
	\begingroup
	\newcommand{\figkw}[1]{\textbf{#1}}
	\newcommand{\figind}{\hspace*{1.2ex}}
	\newcommand{\fighl}{\rowcolor{hlblue}}
	\renewcommand{\arraystretch}{0.8}
	\setlength{\tabcolsep}{0pt}
	\scriptsize
	\begin{tikzpicture}[
			box/.style={draw, inner sep=1.5pt, anchor=north west, font=\ttfamily\scriptsize},
			tag/.style={font=\sffamily\tiny, anchor=south east, inner sep=2pt, align=right},
			num/.style={anchor=north east, inner sep=2pt},
			arr/.style={-latex, semithick},
			arrlabel/.style={font=\sffamily\scriptsize\bfseries},
		]
		\node[box] (b1) at (0,0) {%
			\begin{tabular}{@{}>{\color{gray}}r@{\hspace{3pt}}p{0.97in}@{}}
				1 & r6 = 1000                  \\
				2 & \figkw{call} fun\_5\#5        \\
				3 & r6 += -1                   \\
				4 & \figkw{if} r6 == 0 \figkw{goto} pc+1 \\
				5 & \figkw{goto} pc-4             \\
				6 & r0 = 2                     \\
				7 & \figkw{exit}                  \\
			\end{tabular}};
		\node[tag] at (b1.south east) {eBPF\\bytecode};
		\node[num] at (b1.north east) {\ding{182}};

		\node[box] (b2) at (1.37in,0) {%
			\begin{tabular}{@{}p{1.87in}@{}}
				bb0:                                                \\
				\figind\figkw{br} bb1                                \\
				bb1:                                                \\
				\figind\figkw{br} bb2                                \\
				bb2:                                                \\
				\figind\%0 = \figkw{phi} [1000, bb1], [\%2, bb3]     \\
				\figind\%1 = \figkw{call} helper\#5()               \\
				\figind\%2 = \figkw{add.64} \%0, -1                  \\
				\figind\figkw{condbr.64.eq} \%2, 0, bb4, bb3         \\
				bb3:                                                \\
				\figind\figkw{br} bb2                                \\
				bb4:                                                \\
				\figind\figkw{ret} 2                                 \\
			\end{tabular}};
		\node[tag] at (b2.south east) {\sys IR};
		\node[num] at (b2.north east) {\ding{183}};

		\node[box] (b3) at ($(b2.south -| b1.west) + (0,-0.24in)$) {%
			\begin{tabular}{@{}p{1.92in}@{}}
				\fighl \figind\figkw{slot} \$0 size=8 align=8          \\
				bb0:                                                \\
				\fighl \figind\figkw{slotstore} \$0, 0                 \\
				\figind\figkw{br} bb1                                \\
				bb1:                                                \\
				\figind\figkw{br} bb2                                \\
				bb2:                                                \\
				\figind\%0 = \figkw{phi} [1000, bb1], [\%2, bb3]     \\
				\figind\%1 = \figkw{call} helper\#5()               \\
				\figind\%2 = \figkw{add.64} \%0, -1                  \\
				\figind\figkw{condbr.64.eq} \%2, 0, bb4, bb3         \\
				bb3:                                                \\
				\fighl \figind\%3 = \figkw{slotload} \$0               \\
				\fighl \figind\%4 = \figkw{add.64} \%3, 1              \\
				\fighl \figind\figkw{slotstore} \$0, \%4               \\
				\fighl \figind\figkw{condbr.64.ugt} \%4, 1000000, bb5, bb2 \\
				bb4:                                                \\
				\figind\figkw{ret} 2                                 \\
				bb5:                                                \\
				\fighl \figind\figkw{throw}                          \\
			\end{tabular}};
		\node[tag] at ($(b3.south east)+(0,6.4pt)$) {\sys IR};
		\node[num] at (b3.north east) {\ding{184}};

		\node[box] (b4) at ($(b3.north east) + (0.08in,-0.36in)$) {%
			\begin{tabular}{@{}p{1.12in}@{}}
				\fighl r0 = 0                                 \\
				\fighl *(u64 *)(r10 -8) = r0                  \\
				r6 = 1000                                     \\
				\figkw{call} fun\_5\#5                         \\
				r6 += -1                                      \\
				\figkw{if} r6 == 0 \figkw{goto} pc+7           \\
				\fighl r0 = *(u64 *)(r10 -8)                  \\
				\fighl r0 += 1                                \\
				\fighl *(u64 *)(r10 -8) = r0                  \\
				\fighl \figkw{if} r0 > 1000000 \figkw{goto} pc+1 \\
				\figkw{goto} pc-8                              \\
				\fighl r0 = 0                                 \\
				\fighl \figkw{exit}                            \\
				r0 = 2                                        \\
				\figkw{exit}                                   \\
			\end{tabular}};
		\node[tag] at (b4.south east) {eBPF\\bytecode};
		\node[num] at (b4.north east) {\ding{185}};

		\draw[arr] ($(b1.north east)+(0,-0.22in)$) -- ($(b1.north east -| b2.west)+(0,-0.22in)$)
		node[arrlabel, midway, above=-1pt] {Lift};
		\draw[arr] ($(b2.south west)+(0.45in,0)$) -- ($(b3.north east)+(-0.3in,0)$)
		node[arrlabel, midway, right=2pt] {Transform};
		\draw[arr] ($(b3.north east)+(0,-0.16in)$) -| (b4.north)
		node[arrlabel, pos=0.3, above=-1pt] {Compile};
	\end{tikzpicture}
	\endgroup
	\caption{A sample workflow of running the loop counter pass, shown in
		\sys's textual IR. \ding{182} is the input eBPF bytecode, \ding{183} is
		the lifted \sys IR, \ding{184} is the IR after the pass, and \ding{185} is
		the compiled bytecode. Highlighted lines are added by the pass: a counter in
		a pass-owned frame slot (\texttt{\$0}), placed below the program's own
		stack, and a check on the back edge that branches to \texttt{throw}, which
		the mandatory \texttt{lower\_throw} pass turns into \texttt{ret 0}.}
	\label{fig:sample_wkfl}
\end{figure}

\autoref{fig:sample_wkfl} shows the whole pipeline for one pass, and
\autoref{tab:ir} lists the instructions. The IR differs from LLVM IR in two
ways, each keeping the output close to what the verifier sees.

\begin{table}[h]
  \footnotesize
  \centering
  \begin{tabular}{@{}p{4.1cm}p{3.9cm}@{}}
    \toprule
    \textbf{Syntax} & \textbf{Description}\\
    \midrule
    $v$ = \verb|add.|$W$ $V_1$, $V_2$ & 13 binary ops; \verb|.32| zero-extends. \\
    $v$ = \verb|zext|/\verb|sext.|$F$\verb|.|$W$ $V$ & Extend the low $F$ bits of $V$. \\
    $v$ = \verb|load.|$S$ \verb|[|$V$\verb|+|$o$\verb|]| & Load; \verb|s|$S$ sign-extends. \\
    \verb|store.|$S$ \verb|[|$V_1$\verb|+|$o$\verb|]|, $V_2$ & Store $V_2$ to $V_1+o$. \\
    $v$ = \verb|slotload| \verb|$|$k$ & Load pass-owned slot $k$. \\
    $v$ = \verb|call helper#|$n$\verb|(|$V$, $\cdots$\verb|)| & Helper call (also \verb|kfunc|). \\
    \verb|condbr.|$W$\verb|.|$C$ $V_1$, $V_2$, $B_t$, $B_f$ & $B_t$ if $V_1\,C\,V_2$, else $B_f$. \\
    $v$ = \verb|phi| \verb|[|$V_i$, $B_i$\verb|]|, $\cdots$ & $V_i$ if control came from $B_i$. \\
    $v$ = \verb|ecall#|$n$\verb|(|$V$, $\cdots$\verb|)| & Virtual call, expanded by passes. \\
    \verb|throw| & Terminate the program safely. \\
    $v$ = \verb|opaque| $raw$\verb|(|$V$, $\cdots$\verb|)| & Unmodeled; kept verbatim. \\
    \bottomrule
  \end{tabular}
  \caption{\sys instructions in the textual IR. $v$: VR; $V$: a VR, an exact
    64-bit constant, \texttt{\%arg1}, or \texttt{\%fp}; $W$: width
    (\texttt{32}/\texttt{64}); $S$: access size (\texttt{u8}--\texttt{u64},
    \texttt{s8}--\texttt{s32}); $C$: one of 11 conditions; $o$: offset;
    $B$: basic block.}
  \label{tab:ir}
\end{table}

\boldhdr{Instructions beyond the ISA}
\texttt{throw} returns a configured value from the current function. A
mandatory final pass lowers it to code that first releases what the function
holds (open iterators, ring-buffer reservations, a spin lock, RCU and
non-preemptible sections); a reference it cannot release, such as an acquired
socket, makes the compilation fail with a diagnostic. An \texttt{ecall} is a
call whose meaning a pass supplies by expanding it into ordinary instructions;
the policy must allow it. \texttt{opaque} carries instructions that \sys does
not model (atomics, legacy packet loads) verbatim, with their exact register
uses and definitions.

\boldhdr{Frame slots}
A pass obtains private storage only through a typed frame slot, such as the
loop counter's \texttt{\$0} in \autoref{fig:sample_wkfl}. A slot that may hold
a pointer is 8 bytes, 8-aligned, and written only by full-width stores, which
is the condition under which the verifier tracks a spilled pointer. Code
generation never moves the program's own frame; it places slots and spills
below it (\autoref{sec:implement}).

Code generation returns a map from old to new instruction indices, which \sys uses to
remap the program's BTF line and function information and to map verifier
errors back to the original program. A validator checks the IR's invariants,
including dominance of definitions and frame-slot bounds, after every pass in
debug builds, so a broken invariant is attributed to the pass that caused it.

\subsection{Passes and policy}
\label{subsubsec:pass_design}

\begin{table}[t]
	\footnotesize
	\centering
	\setlength{\tabcolsep}{4pt}
	\begin{tabular}{@{}l>{\raggedright\arraybackslash}p{2.1in}@{}}
		\toprule
		\textbf{Pass} & \textbf{What it does} \\
		\midrule
		\multicolumn{2}{@{}l}{\emph{Flexible data structures} (\S\ref{subsubsec:heap})} \\
		\texttt{arena\_lower} & Runs arena programs on an array map \\
		\texttt{heap\_asan} & Detects arena memory errors (testing) \\
		\midrule
		\multicolumn{2}{@{}l}{\emph{Verifier false rejections} (\S\ref{subsubsec:repair})} \\
		\texttt{stack\_promote} & Keeps spilled values out of stack slots \\
		\texttt{edge\_eq} & Uses \texttt{C} for \texttt{x} where \texttt{x == C} \\
		\texttt{divmod\_range} & Checks the bound of a division result \\
		\texttt{clamp} & Inserts the check that a rejection needs \\
		\midrule
		\multicolumn{2}{@{}l}{\emph{Verification cost} (\S\ref{subsubsec:cost})} \\
		\texttt{forget} & Hides a value so that states can be pruned \\
		\texttt{flip} & Inverts a branch to reorder the search \\
		\midrule
		\multicolumn{2}{@{}l}{\emph{Runtime enforcement} (\S\ref{subsubsec:dynamic_security})} \\
		Pointer check & Bounds stack and map-value accesses \\
		Helper validation & Checks helper arguments and results \\
		Return range & Checks the program's return value \\
		Execution budget & Stops a run at an instruction limit \\
		Division check & Stops a division by zero \\
		Stack sanitizer & Stops uninitialized stack reads (testing) \\
		\bottomrule
	\end{tabular}
	\caption{Selected passes of each use case.}
	\label{tab:passes}
\end{table}

A pass is a statically registered descriptor that names its phase, its
ordering constraints, its defaults, and whether loaders may control it. Phases
run in a fixed order (Canonicalize, Optimize, Instrument, Finalize), and the
order of passes does not depend on the program, so options only select passes.
Enforcement passes run in Instrument, and only lowerings follow them:
\texttt{arena\_lower}, which preserves the meaning of every check it moves,
and the mandatory \texttt{throw} lowering. \sys has 33 transformation passes;
\autoref{tab:passes} lists selected passes of each use case. The 15 that run by
default keep contract P, with one stated exception: a read
of a register that no path defines yields zero instead of a rejection.

An administrator's policy can force a pass (with fixed arguments, such as an
execution budget), deny it, or allow it; a load that contradicts the policy
is rejected. If compilation fails, a load with only optional passes falls back
to the original program, and a load with a forced pass is rejected.

\subsection{Security model}
\label{subsec:rules}

\sys keeps eBPF's security model, in which the verifier is the only authority
on kernel safety. Every program that \sys emits is verified like any other, and
no pass replaces a verifier check. Enforcement passes (contract E) only add
runtime checks, and they target two kinds of failure. The first lies outside
the verifier's domain by design: the verifier trusts each helper to honor its
prototype, and it does not check arena memory or bound the time that a chain of
tail calls runs. \sys cannot inspect a helper's code, but helper validation
checks the helper's interface. If a buggy helper returns a value outside the
range its prototype documents, the program stops before it uses that value.

The second kind is an error in the verifier's own reasoning, which lets a
program leave the verifier's model. A check catches such an error only if its
bound does not come from the verifier's inference about the program. The bound
must come from a fixed fact (the frame size, a map's value size, or a helper's
prototype) or from an administrator's limit. The check must also survive
verification. The verifier removes a compare-and-branch that it believes it can
decide, so such a \emph{cooperative} check is free when the verifier proves it
but disappears exactly when the verifier is wrong. An \emph{independent} check,
an arithmetic mask or a comparison on a copy of the value that the verifier has
been made to forget, always executes. Because whoever controls a loader can
skip the checks that it inserts, defense in depth requires an administrator to
force the pass in the kernel (\autoref{subsec:supervisor}). At a violation, the
access or call does not execute and the program throws. A load with a forced pass
that \sys cannot apply fails instead of falling back to the original program.

\subsection{Feedback loops}
\label{subsec:loops}

\begin{figure}[t]
	\centering
	\footnotesize
	\setlength{\tabcolsep}{2pt}
	\begin{tabular}{@{}r@{\hspace{4pt}}p{3.05in}@{}}
		\multicolumn{2}{@{}p{3.3in}@{}}{\textbf{Source}: \texttt{t = bpf\_ktime\_get\_ns() \% 10; v = a[t];} (\texttt{a}: \texttt{int[10]} in \texttt{.bss}).} \\[1pt]
		\multicolumn{2}{@{}p{3.3in}@{}}{\textbf{Bytecode} (clang 21 \texttt{-O2}): \texttt{23:\,r0 \%= 10}\;\; \texttt{24:\,r0 <<= 2}\;\; \texttt{25:\,r1 += r0}\;\; \texttt{26:\,w3 = *(u32 *)(r1+0)}} \\
		\midrule
		0 & Original, 33 instructions. Rejected at 25: \emph{math between map\_value pointer and register with unbounded min value}. The log shows \texttt{R0=scalar()}: Linux 6.12 derives no range from \texttt{\%}. \\
		1 & Default pipeline, 23 instructions. Same error at original instruction 25. \\
		2 & Directive \texttt{clamp(size:25:1:39:0)}: guard $0 \le \texttt{r0} \le 39$ before 25. Rejected at 26: \emph{R1 max value is outside of the allowed memory range}. \\
		3 & Directive \texttt{clamp(ptr:26:0:36)}: bound the variable offset of \texttt{r1} to 36 (a 4-byte load in a 40-byte value). \textbf{Accepted}, 27 instructions. \\
	\end{tabular}
	\caption{The repair loop on Linux 6.12.120. Each round loads one program;
		four verifier runs take 353\,\textmu s in total and \sys compiles in
		863\,\textmu s. With \texttt{divmod\_range} enabled, one compile
		suffices.}
	\label{fig:worked}
\end{figure}

\boldhdr{Repair loop}
The repair loop loads the program, parses the verifier's error and the
register state at the failing instruction, and maps that instruction back to
the original program. A rule for each class of error turns the state into a
directive for \texttt{clamp}, such as a bound on an offset or a size, or a
null check. The loop adds one directive per round, recompiles the original
bytecode with all directives so far, and reloads, until the program loads, no
rule applies, or 12 rounds have passed. In \autoref{fig:worked}, two rounds
turn a rejected array access into an accepted one. Because a directive's bound
comes from the path that failed, a check in a function that several paths share
can cut off a valid call on another path; the loop reports such a repair as a
narrowing.

\boldhdr{Search loop}
The search loop lowers verification cost with two passes that keep contract P:
they never change
what a program computes. The verifier stops exploring a path when it reaches
an instruction in a state that an earlier visit already covers. Paths that
meet at a merge point often differ only in a scalar that the program never
uses again, such as a constant that each branch sets differently. This
difference keeps their states unequal, so the verifier explores the code after
the merge once for every path. \texttt{forget} removes such a difference. At
the start of a merge block, it passes one register through an identity that
the verifier cannot see through: it stores the value into the upper half of a
stack slot and loads it back, which is exact when the value fits in 32 bits,
or it xors the value twice with a value that the verifier does not know. At
run time the register keeps its value, but the verifier now treats it as
unknown on every path, so the states at the merge become equal and the
verifier prunes every path after the first. If a later instruction needs the
forgotten value, the program no longer verifies. \texttt{flip} inverts a
conditional branch and swaps its two targets. The program still computes the
same result, but the verifier explores the side that falls through first and
prunes the other side against the states it recorded on the first side, so the order of
the two sides decides which states are available for pruning.

A candidate is a merge block and a register for \texttt{forget}, or a
conditional branch for \texttt{flip}. The loop loads each candidate on the
target kernel, reads the number of instructions that the verifier processed,
and keeps a change only if the program still verifies and costs less. It
stops when no candidate lowers the cost or the load budget is spent. Because
the verifier's pruning differs between kernels, the result applies to the
kernel that the loop ran on.

\subsection{\sys inside the kernel}
\label{subsec:supervisor}

To enforce an administrator's passes (\autoref{subsubsec:dynamic_security}),
the \sys core can be built into the kernel, where it runs inside \texttt{BPF\_PROG\_LOAD},
after the program is copied in and before the verifier. A loader requests it
with a flag and option strings, and a policy that only \texttt{CAP\_SYS\_ADMIN}
may change decides which passes run for which loads, forcing or denying
individual passes. Because the compiler runs inside a system call, its resources are
bounded. The kernel reserves the compiler's memory before compilation and charges it
to the loader's memory cgroup, a static bound on its deepest call chain
(6,912 bytes) is checked on every build, and a work budget and fatal signals
stop it. Under a forced pass, every failure rejects the load, so no loader can
slip a program past the policy. A load that requests nothing takes the
unmodified path.

\subsection{Verifier hints}
\label{subsec:hints}

In the kernel, a loader may also attach \emph{hints}: advice about facts that
the verifier would otherwise search for, which the verifier checks before it
uses them, so that a wrong hint can cause a rejection but never the acceptance
of an unsafe program. An \textbf{invariant} states that a register or stack
slot lies in a range at an instruction; the verifier adopts the range only if
its own inferred range lies inside it, so its state only becomes more abstract, and it
prunes more paths, as widening does. A \textbf{contract} states the argument
and return ranges of a global function. The verifier checks them at every call
and exit before it assumes them. The search loop produces invariants directly.
Each \texttt{forget} site names an instruction and a register of the original
program, so \sys can ship the search result as hints on the unmodified program
instead of rewriting it.

\section{Implementation}
\label{sec:implement}

The \sys core is a Rust library of 21.2K lines,
of which 8.9K implement the passes. It has no dependencies and does not use
the standard library, so the same source builds for user space and, with the
kernel's Rust toolchain, for the kernel. Because it handles untrusted input
inside a system call, it never panics, never recurses in
proportion to its input, and makes every allocation fallible. We used Claude Code to assist with refactoring the
\sys engine and fixing its bugs.

In user space, we extend libbpf~\cite{libbpf} and bpftool~\cite{bpftool}: after
libbpf relocates a program, it calls the core, remaps the program's BTF
function and line information through the instruction map, and reads kfunc
signatures from the kernel's BTF.
The kernel integration targets Linux 6.12.120. Verifier hints add about 600 lines to the verifier behind their own
configuration option.

\section{Evaluation}
\label{sec:evaluation}

We evaluate each use case of \autoref{subsec:case_studies} and the costs and
correctness of \sys:
(1) Can arena programs run where the arena is unavailable, and what does the
heap sanitizer detect at what cost? (\autoref{subsec:eval_ds})
(2) How many valid programs that the verifier rejects does \sys repair, under
which contract, and does it keep buggy programs out? (\autoref{subsec:flexibility})
(3) How much verification cost does \sys remove, and what does it add at load time? (\autoref{subsec:eval_cost})
(4) Do the enforcement passes mitigate known vulnerabilities? (\autoref{subsec:security})
(5) What do the runtime checks cost? (\autoref{subsec:overhead})
(6) What evidence do we have that passes keep their contracts? (\autoref{subsec:correctness})

\boldhdr{Setup}
Unless stated otherwise, we load programs on vanilla Linux 6.12.120, the
long-term kernel of Debian~13 and RHEL~10, in KVM guests on a 16-core AMD EPYC
4545P host with 60\,GB of memory. As a kernel without the arena, we use Linux
6.6.163, and to compare verification cost across kernels we add Linux 6.18.66.
The reference compiler is clang~21 with \texttt{-O2 -mcpu=v4}. For the network
measurement, a second node on the same LAN generates the traffic. Each experiment
enables only the passes of the use case it evaluates.

\subsection{Flexible data structures}
\label{subsec:eval_ds}

\boldhdr{Arena programs without the arena}
We compile the 19 arena programs of the Linux 6.12 selftests and the 16
programs of our data-structure benchmark once, and load them natively on 6.12,
with \texttt{arena\_lower} on 6.12, and with \texttt{arena\_lower} on 6.6,
which has no arena. Of the 35 programs, 32 load natively on 6.12, 31 with the
lowering on 6.12, and 27 with the lowering on 6.6. The remaining programs are
selftests that must fail. Every program that runs in all three settings produces the same
results. The lowering
also runs programs that 6.12 rejects natively: an XDP program that allocates an
object per packet loads on both kernels and takes 11\,ns per packet. On the
benchmark, the lowering raises the verifier's work by a median of
1.32$\times$.

\boldhdr{Performance}
\autoref{tab:datastructure} compares backends on one source for a list, a
binary search tree, and a hash table with 64K keys, all built on the same
allocator, so the table measures the backends rather than the allocators. The
kernel module, which runs the same C code natively, is the fastest backend.
The lowered heap costs 1.04--1.29$\times$ the arena, because each dereference
takes four instructions instead of two, and both are more than 60$\times$
faster than the kernel's own \texttt{bpf\_list} and \texttt{bpf\_rbtree} for
allocation and insertion, which pay for \texttt{bpf\_obj\_new} and a lock on
every operation.

\begin{table}[t]
	\footnotesize
	\centering
	\setlength{\tabcolsep}{2.5pt}
	\begin{tabular}{@{}lrrrrrr@{}}
		\toprule
		\textbf{Operation} & \textbf{KM} & \textbf{Arena} & \textbf{+asan} & \textbf{Lowered} & \textbf{+asan} & \textbf{Kernel} \\
		\midrule
		alloc + free        & 0.55  & 2.11  & 5.13  & 2.20  & 6.76  & 264.2 \\
		list insert         & 0.72  & 1.86  & 3.82  & 2.40  & 3.97  & 145.4 \\
		list traverse, node & 0.75  & 0.93  & 1.56  & 1.17  & 1.71  & 10.90 \\
		BST lookup          & 82.72 & 100.5 & 128.6 & 106.1 & 133.5 & n/a \\
		hash lookup         & 4.41  & 5.16  & 10.70 & 6.38  & 11.21 & 15.47 \\
		\bottomrule
	\end{tabular}
	\caption{Median latency (ns) per operation for one source and one
		allocator on Linux 6.12.120, 7 rounds of 15 repetitions. KM: kernel
		module. Lowered: \texttt{arena\_lower}. +asan: with
		\texttt{heap\_asan}. Kernel: \texttt{bpf\_list},
		\texttt{bpf\_rbtree}, hash map (no rbtree search on 6.12).}
	\label{tab:datastructure}
\end{table}

\boldhdr{Heap sanitizer}
We inject seven memory errors into the benchmark: reads and writes after
free, a read past an object, a double free, a wild pointer, a null pointer, and
a pointer outside the arena. Without \texttt{heap\_asan}, all seven go
unnoticed; with it, every configuration detects all seven, on 6.12 and 6.6, and
error-free runs report nothing. The sanitizer slows heap operations by
1.28--2.43$\times$ on the arena (\autoref{tab:datastructure}) and multiplies
the verifier's work by a median of 7.5$\times$, mostly in the loops that poison
freed objects; no program approaches the verifier's limit, and the search loop
of \autoref{subsubsec:cost} reduces this work by up to 4.0$\times$ without
affecting detection.

\subsection{Verifier false rejections}
\label{subsec:flexibility}

A false rejection needs ground truth that the program is valid, which reports
in the wild do not provide: most rejected programs in public reports are
buggy~\cite{bpfix}. We therefore use two sets of programs in which validity holds by
construction, and buggy programs as a control.

\boldhdr{Compiler-induced rejections}
We collect 956 sources from the kernel selftests, bcc's libbpf-tools,
libbpf-bootstrap, xdp-tools, and sched\_ext schedulers, which yield 2,645
programs that Linux 6.12 accepts when built with the reference compiler. We
rebuild every source with 15 other configurations, covering clang~17 to~21 at
all optimization levels and GCC. A rejected rebuild is a false rejection, with
the reference build as proof; 317 programs are falsely rejected in some
configuration.

\begin{table}[t]
	\footnotesize
	\centering
	\setlength{\tabcolsep}{3pt}
	\begin{tabular}{@{}lrrrr@{}}
		\toprule
		\textbf{Programs (kernel)} & \textbf{Rejected} & \textbf{P} & \textbf{+G} & \textbf{+checks from log} \\
		\midrule
		Compiler-induced (6.12)          & 317 & 182 & 188 & 205 \\
		\quad outside \texttt{-O0}        & 201 &  75 &  81 & 101 \\
		Version-induced (6.12)           &  55 &   5 & --  & 53 \\
		Version-induced (6.6)            &  71 &  16 & --  & 67 \\
		Valid source, BPFix (6.12)       &  30 &   9 & --  & 13 (4 N) \\
		Buggy source, BPFix (6.12)       & 191 &   0 & --  & 19 (4 N) \\
		\bottomrule
	\end{tabular}
	\caption{Rejected programs that load after repair, cumulative by contract.
		P: re-encoding passes only. +G: plus \texttt{divmod\_range}. +checks:
		plus the repair loop's \texttt{clamp} checks (N: narrowings among them).
		Version-induced checks take their bounds from the newer verifier.}
	\label{tab:rejected}
\end{table}

\autoref{tab:rejected} shows that the re-encoding passes alone repair 182 of
the 317 programs (57\%) without inserting any check, most of them through
\texttt{stack\_promote} and \texttt{edge\_eq}, and that the repair loop raises
the total to 205. With every default pass on, none of the 2,645 known-good
programs is rejected.

\boldhdr{Version-induced rejections}
Verifier improvements reach only new kernels. For real programs whose
identical bytecode Linux 7.2.8 accepts and 6.12 rejects, the repair loop takes
its bounds from the newer verifier's log and repairs 53 of 55
(\autoref{tab:rejected}).

\vspace{0.05in}\noindent\textbf{Are the checks guards?}
An inserted check is a guard if it never fires, and is a narrowing if it can stop
a valid execution. The verifier that rejected the program cannot tell the two
apart. We tell them apart with a more precise verifier, that of the newer kernel. We build
each repaired program a second time with the check's trap replaced by a load
from address 0, which a verifier rejects whenever the load is reachable; if the
precise verifier accepts this program, the trap is unreachable on every path,
and the repaired program computes what the original computes. With this test,
we certify all 133 repairs, on 6.12 and 6.6, of programs that the newer kernel
accepts: every inserted check is a guard, so the checks express facts that the
older verifiers cannot derive but that hold. As a control, the precise
verifier rejects all 128 programs whose guard bound we tighten just past what
is provable.

\boldhdr{Buggy programs stay rejected}
BPFix~\cite{bpfix} reproduces 235 rejected programs and labels each as a bug
or a valid program. Re-encoding loads none of the 191 buggy programs, and the
repair loop loads 19 of them, each only behind an explicit check; in 16 of the
19, the check is of the kind the developers later added by hand. No buggy
program loads silently.

\boldhdr{Comparison with BCF}
BCF~\cite{BCF2025SOSP} extends the verifier with proofs that a checker in
the kernel validates. The two approaches are complementary: BCF removes
precision limits that no re-encoding can remove, at the cost of a new trusted
checker~\cite{keel}, whereas \sys needs no kernel change and repairs the
rejections that compilers cause.

\subsection{Verification and Load Cost}
\label{subsec:eval_cost}
\label{subsec:loadtime}

\boldhdr{Cost across kernels}
The verifier's cost is not monotone across kernels. On identical objects,
the 100 most expensive BCF programs cost a median of 54,545 processed
instructions on 6.6.163, 50,699 on 6.12.120, and 438,736 on 6.18.66. Of 300
\texttt{tracexec} programs, the three kernels reject 112, 56, and 120 as too
complex, and every program that uses more than half of the budget on 6.12 is
rejected on 6.18. We traced this rise to one
change in Linux 6.14, which keeps exact helper stack arguments after a call so
that the verifier prunes fewer states; undoing it restores 6.12's cost for 6,837 of 6,861
programs. A program near the limit can thus break on a kernel upgrade for
reasons unrelated to the program.

\boldhdr{Reducing verification cost}
The search loop repairs every complexity breakage of \texttt{tracexec} that we
reproduce, without a source change. The security backport in Linux
6.6.64--6.6.69~\cite{tracexec55} rejects 15 of its programs on 6.6.66, Linux
6.6.163 rejects 13, the move to clang 20 and 21~\cite{tracexec105} makes 6.12
reject 7, and 6.18 rejects 32 release programs that 6.12 accepts. After the
search, all 67 load, the most expensive at 179,292 processed instructions,
under a fifth of the limit. Each repaired program keeps one
to three \texttt{forget} sites and produces the same event stream as the
original. On the 100 most expensive BCF programs that 6.12
accepts, the search reduces the verifier's work by a median of 4.6$\times$ and
up to 6.4$\times$ at the same runtime speed, and four iterator selftests
become 213--294$\times$ cheaper. Shipped as hints on the unmodified program
instead of rewrites, which requires the kernel's hint extension, the same sites repair all 56 \texttt{tracexec} programs
that 6.12 rejects, including 16 that \sys cannot rewrite, and cost less than
the rewrite on all 32 BCF bytecodes (\autoref{tab:hints}).

\begin{table}[t]
	\footnotesize
	\centering
	\setlength{\tabcolsep}{3pt}
	\begin{tabular}{@{}lrrr@{}}
		\toprule
		\textbf{Programs (6.12)} & \textbf{Stock} & \textbf{Rewrite} & \textbf{Records} \\
		\midrule
		\texttt{tracexec} release, rejected (28) & rejected & 3,941 & 3,919 \\
		\texttt{tracexec} debug, rejected (16)   & rejected & n/a   & 3,978--4,058 \\
		BCF, 32 bytecodes                        & 50,851   & 12,165 & 10,008 \\
		Iterator selftests (4)                   & 17,022--21,037 & 65--108 & 48--71 \\
		\bottomrule
	\end{tabular}
	\caption{Processed instructions (median or range) without help, after the
		search's rewrite, and with the same sites as hint records on the
		unmodified program.}
	\label{tab:hints}
\end{table}

\begin{figure}[t]
	\centering
	\includegraphics[height=1.45in]{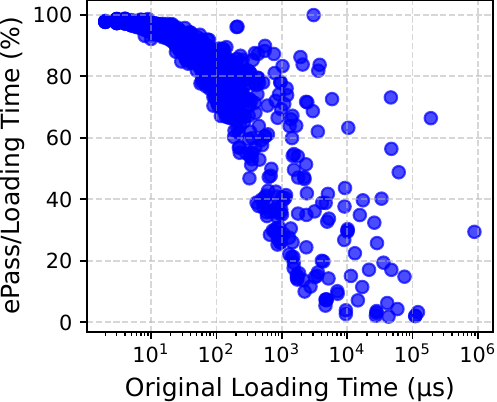}
	\caption{\sys's share of each program's load time, against the load time
		without \sys (2,645 known-good programs, Linux 6.12.120).}
	\label{fig:loading_overhead}
\end{figure}

\boldhdr{Load cost}
The loader hook compiles each program once, and the verifier checks it once;
the repair and search loops run only for rejected programs or once per
deployment. Compilation takes a median of 346\,\textmu s, a fixed cost that
\autoref{fig:loading_overhead} relates to each program's load. For small
programs, which verify in tens of microseconds, compilation dominates the
load; for the programs whose verification takes 10\,ms or more, \sys adds a
median of 27\%. The default passes also shrink programs by 4.3\% and reduce the
verifier's work by 2.3\%. Built into the kernel, \sys leaves every load that
does not request it unchanged: all 2,645 known-good programs get the same
result and instruction count as on vanilla 6.12.

\subsection{Security}
\label{subsec:security}

\begin{table}[t]
	\footnotesize
	\centering
	\setlength{\tabcolsep}{3pt}
	\begin{tabular}{@{}>{\raggedright\arraybackslash}p{3.3cm}r>{\raggedright\arraybackslash}p{1.6cm}>{\raggedright\arraybackslash}p{1.45cm}@{}}
		\toprule
		\textbf{Bug class} & \textbf{CVEs} & \textbf{Pass} & \textbf{Bound} \\
		\midrule
		Out-of-bounds stack or map-value access after a wrong verifier decision & 21 & pointer check & frame, value size \\
		Nullable helper result used before its null check & 2 & pointer check & helper prototype \\
		Division by zero after a verifier rewrite & 2 & division check & zero divisor \\
		Unbounded execution accepted by the verifier & 2 & execution budget & admin.\ limit \\
		Malformed instruction encoding & 1 & lifting & --- \\
		\midrule
		Total & 28 & & \\
		\bottomrule
	\end{tabular}
	\caption{eBPF CVEs disclosed from 2020 to 2026 that \sys
		mitigates, by bug class.}
	\label{tab:cve}
\end{table}

Verifier bugs are the main source of eBPF vulnerabilities, because a program
that the verifier wrongly accepts runs with kernel privilege. We study the eBPF
CVEs disclosed from 2020 to 2026 and find that \sys mitigates 28 of them
(\autoref{tab:cve}): its enforcement passes stop 27, and its lifter rejects one.
We reproduce each bug on a kernel
that contains it, and with the enforcement passes forced, \sys stops the
program that triggers it.
Each mitigation rests on a check whose
bound does not depend on the verifier's reasoning about the program
(\autoref{subsec:rules}), so the check remains in force when the verifier is
wrong.

\boldhdr{Out-of-bounds access}
Most of these vulnerabilities follow one pattern. The verifier misjudges the
range of a value, prunes a state that it should have explored, or rewrites an
instruction incorrectly, and the program uses the resulting value to access
the stack or a map value out of bounds; an attacker turns this access into
arbitrary reads and writes of kernel memory. The pointer check, in its independent form, bounds every stack and map-value
access by the frame size or by the map's value size, so the access fails
regardless of what the verifier concluded.

\boldhdr{Other classes}
The pointer check tests a nullable helper result at its use, the division
check stops a division by zero that a verifier rewrite lets through, and the
execution budget bounds a loop that never terminates. \sys rejects the
malformed instruction encoding when it lifts the program.

\subsection{Runtime Cost of Checks}
\label{subsec:overhead}

\begin{table}[t]
	\footnotesize
	\centering
	\setlength{\tabcolsep}{4pt}
	\begin{tabular}{@{}llrr@{}}
		\toprule
		\textbf{Pass} & \textbf{Form} & \textbf{Inserted} & \textbf{Remain} \\
		\midrule
		\texttt{loop\_counter} & coop. & 218 & 54 \\
		Return range       & coop.  & 158   & 0 \\
		                   & indep. & 154   & 154 \\
		Execution budget   & coop.  & 158   & 20 \\
		                   & indep. & 181   & 106 \\
		Helper validation  & coop.  & 6,028 & 77.8\% \\
		Pointer check      & coop.  & 3,810 & 0 \\
		                   & indep. & 1,453 & 1,107 \\
		Stack sanitizer    & coop.  & 355   & 345 \\
		\texttt{clamp} (repair loop) & coop. & 101 & 100 \\
		\texttt{divmod\_range} & coop. & 371 & 371 \\
		\bottomrule
	\end{tabular}
	\caption{Checks inserted into known-good programs and left after the
		6.12 verifier loads them, by cooperative or independent form.}
	\label{tab:checks}
\end{table}

\autoref{tab:checks} counts the checks that passes insert into known-good
programs and those that remain after the 6.12 verifier loads them. A check
that the verifier can prove costs nothing at run time, because the verifier
removes it. Which checks remain depends on the program and the verifier.
A pass states a property as a check, the verifier proves
and removes what it can, and only the rest runs; a removed check is thus a proof and costs nothing at run time.
Independent checks, which always run, are also cheap. On four xdp-tools
programs, cooperative and independent checks cost 0.98--1.04$\times$ the run
time of the program without them, within the variation between loads. An
execution budget shared across tail calls adds one per-CPU map access to each
run and costs 1.04--1.16$\times$; the largest ratio comes from an added 0.8\,ns on a program
that runs in 5\,ns. This budget stops a chain of 34 tail-called programs
after 9.

\begin{table}[t]
	\footnotesize
	\centering
	\setlength{\tabcolsep}{4pt}
	\begin{tabular}{@{}lrrr@{}}
		\toprule
		\textbf{Benchmark} & \textbf{Unmodified} & \textbf{Default} & \textbf{Enforce} \\
		\midrule
		Null syscall & 0.160 & $-$0.2\% & +0.6\% \\
		open/close   & 0.845 & $-$1.7\% & +0.2\% \\
		stat         & 0.374 & $-$1.1\% & +0.1\% \\
		fork         & 71.4  & +0.1\%   & +0.5\% \\
		exec         & 230.4 & +0.1\%   & +0.3\% \\
		shell        & 544.2 & +0.2\%   & 0.0\%  \\
		AF\_UNIX     & 15.43 & +1.9\%   & +2.4\% \\
		\midrule
		PostMark (s) & 0.865 & $-$0.2\% & $-$0.1\% \\
		\bottomrule
	\end{tabular}
	\caption{Falco's eBPF probe (339 programs) on Linux 6.12.120: lmbench
		latency in \textmu s and PostMark run time in seconds, medians of 36
		interleaved rounds. Unmodified: the probe without \sys. Default and
		Enforce: change relative to the unmodified probe, with \sys's default pipeline and with the enforcement
		set added (pointer check, helper validation, return range, and execution
		budget, in their independent forms).}
	\label{tab:falco}
\end{table}

\boldhdr{End-to-end cost on Falco}
To measure the checks in a deployed tool, we run Falco's capture
library~\cite{falco} with its modern eBPF probe and the library's example
consumer, which reads every event; the Falco daemon and its rule engine are not
part of the measurement. The probe attaches 339 programs to raw tracepoints,
and two dispatchers tail-call one program per system call. We run
lmbench~\cite{mcvoy1996lmbench} and PostMark~\cite{katcher1997postmark} in a
guest with 6 vCPUs and place the benchmark and the consumer on separate vCPUs.
The unmodified probe does not load on Linux 6.12.120 with any clang from 17
to 21, with or without \sys: one program reads a tracepoint argument that this
kernel treats as a scalar, and with clang 20 and 21 another program exceeds the
verifier's instruction limit. Every configuration therefore loads the same
object, built with clang 19 and a five-line change that makes the first program
read the argument through a helper.

\autoref{tab:falco} shows that \sys changes every benchmark by at most
2.4\% relative to the unmodified probe, and the enforcement set adds 0.5\% on
average. The default pipeline makes
open/close and stat 1.1--1.7\% faster, because it shrinks the probe by 13.7\%,
from 152,513 to 131,604 instructions. The enforcement set inserts 897 bounds
checks, 1,670 helper checks, and 101 budget checks, all of which remain after
loading. It changes every row by at most 0.6\% except AF\_UNIX, where the
default pipeline alone already adds 1.9\%. Measured with the kernel's
per-program statistics, the probe's programs take 118.8\,ns per run on average without
\sys and 118.9\,ns with the enforcement set. Return range inserts no check,
because raw-tracepoint programs have no restricted return value, and the
budget needs a runtime check only in the 42 programs that contain a loop.
Sharing the budget along the tail-call chain adds 1.4\% to the null system
call. With the added checks, one program that the benchmarks do not run would
exceed the 512-byte stack; because the loader requested the passes as
optional, \sys loads that program uninstrumented.

\begin{table}[t]
	\footnotesize
	\centering
	\setlength{\tabcolsep}{3pt}
	\begin{tabular}{@{}lrrrrrr@{}}
		\toprule
		& \multicolumn{3}{c}{\textbf{TCP\_STREAM (Mbps)}} & \multicolumn{3}{c}{\textbf{TCP\_RR (\textmu s)}} \\
		\cmidrule(lr){2-4}\cmidrule(l){5-7}
		\textbf{Program} & \textbf{Unmod.} & \textbf{Default} & \textbf{Budget} & \textbf{Unmod.} & \textbf{Default} & \textbf{Budget} \\
		\midrule
		Parser      & 461.3 & +1.2\%   & +1.8\%   & 22.27 & +0.2\% & +0.2\% \\
		Forward     & 421.4 & $-$0.3\% & +0.1\%   & 22.55 & 0.0\%  & +0.1\% \\
		Dump        & 402.4 & +0.1\%   & $-$0.1\% & 22.89 & +0.1\% & 0.0\%  \\
		Matrix      & 433.7 & $-$1.2\% & $-$3.3\% & 22.46 & +0.1\% & +0.4\% \\
		\bottomrule
	\end{tabular}
	\caption{XDP programs under netperf on Linux 6.12.120: throughput with
		64-byte messages and mean round-trip time with 64-byte requests,
		medians of 9 interleaved rounds. Unmod.: the program without \sys.
		Default: change with \sys's default pipeline. Budget: change with the
		default pipeline plus the execution-budget pass, which stops a run
		after $10^6$ executed instructions.}
	\label{tab:xdp}
\end{table}

\boldhdr{Network throughput and latency}
We attach four XDP programs in native mode to the network interface of one
node and run netperf~\cite{netperf} from a peer node over the LAN:
\texttt{TCP\_STREAM} with 64-byte messages and \texttt{TCP\_RR} with 64-byte
requests and responses.
The programs come from xdp-tools~\cite{xdp-tools}, except the last: the packet
parser of xdp-bench; xdp-forward, which performs its full parse and FIB lookup
and then passes the packet instead of redirecting it; xdpdump, which copies
every packet to a user-space reader; and a $16\times16$ matrix loop over a
per-CPU map that we wrote for this measurement. We compare each program
without \sys, with the default pipeline, and with the default pipeline plus
the execution budget at a limit of $10^6$ instructions, in its independent
form; no run reaches the limit, so the budget's cost is that of its counting
and checks. \autoref{tab:xdp} shows that
the default pipeline and the execution budget change throughput by at most
1.8\% and latency by at most 0.4\%, except that the budget lowers the matrix
program's throughput by 3.3\%. On average over the four programs, the budget
lowers throughput by 0.4\% and raises latency by 0.2\%. The budget inserts checks only into the two
programs with loops, one into the parser and two into the matrix loop; into
the other two it inserts nothing, because \sys discharges an acyclic program's
budget statically. In the matrix program, the checks raise the run
time per packet from 214 to 312\,ns, which a 22\,\textmu s round trip mostly
hides.

\subsection{Correctness}
\label{subsec:correctness}

\boldhdr{Contract P}
We check that preserving passes preserve results at three levels. First, a reference
eBPF interpreter runs every IR test before and after each pass. Second, no program that
the kernel accepts is rejected after \sys, across 2,645 known-good and 6,862
BCF programs on 6.12 and 1,980 programs on 6.6. Finally,
repaired programs produce the same results as the reference build of the same
source under \texttt{BPF\_PROG\_TEST\_RUN} for all 98 programs that the harness
can run, and lowered arena programs match native ones
(\autoref{subsec:eval_ds}).

\boldhdr{Formally Verified Passes}
Beyond testing, we formalize the semantics of \sys's IR in Lean~4. For every
pass, we state a specification that follows its contract and its
description independent of the verifier, and we prove, with machine-checked proofs that use only Lean's
standard axioms, that the pass meets it for every input. A preserving pass computes the same results as the original. A guard
or a narrowing changes no result of a run in which its check passes. An
enforcement pass stops a run exactly when the run violates its property and
otherwise behaves as the original. The semantics treats memory, helpers, and
kfuncs as arbitrary, so the theorems hold for any memory model and
helper behavior.
The proofs assume that the \sys core implements the Lean definitions
correctly.

\boldhdr{Contracts G and N}
Whether a guard's check can fail depends on the program, so certificates
check each output: the more precise verifier proves, program by program, that
the inserted check never fires (\autoref{subsec:flexibility}). Narrowings change
results by design, and the repair loop reports each one.

\boldhdr{Contract E}
On real programs, \texttt{heap\_asan} traps every injected error and stays silent on error-free
runs (\autoref{subsec:eval_ds}), and every run that the stack sanitizer stops
reads uninitialized stack bytes.

\section{Related Work}
\label{sec:related}
Safely extending the OS has motivated decades of
research~\cite{SFI1993SOSP,SPIN1995SOSP,VINO1996OSDI,Singularity2007} from
type-safe languages to software-based fault isolation. Recent eBPF work falls
into three areas:

\boldhdr{Verification Precision} A substantial line of work aims to improve
the verifier, including testing~\cite{BPFEmbedding2024OSDI} and
verifying~\cite{Verifier2023CAV} its correctness. Exoverifier~\cite{exoverifier},
VEP~\cite{VEP2025NSDI}, and BCF~\cite{BCF2025SOSP} move parts of verification
to user space and check proofs or annotations in the kernel, and
PREVAIL~\cite{prevail} is a more precise user-space verifier. Keel~\cite{keel}
found that BCF's proof checker accepted forged proofs. These efforts change what the verifier can
prove and add a trusted checker to the kernel. By default, \sys instead changes the
program so that the deployed verifier proves it, and uses only the verifier's
existing outputs. Its optional hints do extend the verifier. They follow lightweight bytecode
verification~\cite{rose1998lightweight} and abstraction-carrying
code~\cite{albert2004acc}. The compiler ships a fixpoint, and the verifier
checks it with its own range analysis, without a separate proof checker. Kops~\cite{kops}
justifies each new native operation by a sequence of ordinary eBPF instructions
that the verifier checks, a similar division of trust for a different goal.
BPFix~\cite{bpfix} repairs source code with a language model; \sys repairs bytecode deterministically at load time.

\boldhdr{Runtime Safety} Several systems check eBPF execution at run time to
cover the limits of static verification. SafeBPF~\cite{safebpf} enforces runtime memory
safety with software fault isolation, plus hardware assistance from the ARM Memory
Tagging Extension. MOAT~\cite{moat} isolates eBPF programs using Intel MPK.
BeeBox~\cite{BeeBox2024Security} builds an SFI-like sandbox against transient
execution attacks. HIVE~\cite{hive} provides a hardware-assisted isolated execution
environment for eBPF on AArch64 using pointer authentication.
These systems protect the kernel from an eBPF program. The address sanitizer
of the arena library~\cite{libarena} and KASAN checks emitted by the
JIT~\cite{bpfjitkasan} target memory errors, but the former needs LLVM~22 and
a source rebuild, and the latter covers only kernel memory in KASAN builds. \sys's
heap sanitizer protects a program's own arena objects, works on compiled
bytecode, and runs on the long-term kernel. \sys adds no runtime:
its checks are ordinary instructions that the verifier checks.

\boldhdr{Flexibility and Performance} KFlex~\cite{kflex} provides support for
dynamic loops and heap memory for eBPF programs. It introduces a new runtime
with an external watchdog. The BPF arena~\cite{bpfarena} brings a
program-managed heap upstream; \sys lowers arena programs for kernels and
program types without it. Merlin~\cite{merlinbpf} uses LLVM passes to optimize
eBPF bytecode. KFuse~\cite{kfuse} merges chains of eBPF programs. Rex~\cite{rex}
similarly targets the language-verifier gap, but replaces eBPF with safe Rust extensions plus a lightweight
runtime. In contrast, \sys keeps eBPF and the kernel verifier and closes part of
this gap by compiling for the verifier.

\section{Conclusion}
\label{sec:conclusion}
Static verification makes eBPF safe to deploy but rejects valid programs,
breaks working ones after benign changes, and cannot check run-time properties. \sys compiles bytecode for the
deployed verifier, which remains the only gatekeeper. It repairs false
rejections, runs arena programs without the arena, and reduces verification
cost. It mitigates 28 CVEs, and its enforcement passes add 0.5\% on average
with Falco's probe attached. Many eBPF limits now fixed in the verifier
can instead be fixed by passes.

\section*{Acknowledgements}
This work was supported by the eBPF Foundation and in part by National Science
Foundation (NSF) grants CNS-2317751 and CCF-2318937.
Additional support came from PRISM, one of seven centers in JUMP~2.0,
a Semiconductor Research Corporation program sponsored by DARPA.
We used the NSF-supported Chameleon
testbed~\cite{keahey2020lessons} for development and evaluation.

{
  \bibliographystyle{plain}
  \bibliography{bib/reference,bib/ebpf,bib/related,bib/cve,bib/revision}
}

\clearpage
\begin{appendices}
\newcommand{\paperref}[1]{\ref{#1}}
\section{Passes Used in the Paper}
\label{sec:supp-passes}

\begin{table*}[!b]
	\footnotesize
	\centering
	\setlength{\tabcolsep}{4pt}
	\begin{tabular}{@{}lcp{5.05in}@{}}
		\toprule
		\textbf{Pass} & \textbf{Contract} & \textbf{What it does} \\
		\midrule
		\multicolumn{3}{@{}l}{\emph{Flexible data structures} (\S\paperref{subsubsec:heap}, \S\paperref{subsec:eval_ds})} \\
		\texttt{arena\_lower} & P & Runs an arena program on a one-entry array map that the loader substitutes for the arena, masks every arena offset into that map, and inlines a page allocator. \\
		\texttt{heap\_asan} & E & Checks every arena access against a shadow kept in the arena, with redzones around objects and a quarantine for freed ones; a testing tool. \\
		\midrule
		\multicolumn{3}{@{}l}{\emph{Verifier false rejections} (\S\paperref{subsubsec:repair}, \S\paperref{subsec:flexibility})} \\
		\texttt{stack\_promote} & P & Keeps values that the program parks in stack slots in SSA values, so that the verifier cannot lose their bounds through the slot. \\
		\texttt{edge\_eq} & P & On the edge where \texttt{x == C} holds, replaces values computed from \texttt{x} by constants. \\
		Six more re-encodings & P & Rewrite compiler idioms that the verifier tracks imprecisely, such as GCC's branch-free null test and its over-aligned frame addresses, into forms that it tracks exactly. \\
		\texttt{divmod\_range} & G & After an unsigned division or remainder by a constant, adds a check of the result's bound that cannot fail, for verifiers that do not derive the bound. \\
		\texttt{clamp} & G/N & Inserts the bounds, size, or null check that the repair loop derives from a rejection, at the failing instruction. \\
		\texttt{loop\_counter} & N & Bounds every loop by a counter and stops the program when a loop reaches the bound. \\
		\midrule
		\multicolumn{3}{@{}l}{\emph{Verification cost} (\S\paperref{subsubsec:cost}, \S\paperref{subsec:eval_cost})} \\
		\texttt{forget} & P & Passes a register through an identity that the verifier cannot see through, so that states that differ only in that register become equal and are pruned. \\
		\texttt{flip} & P & Inverts a conditional branch and swaps its targets, which changes the order in which the verifier explores the two sides. \\
		\midrule
		\multicolumn{3}{@{}l}{\emph{Runtime enforcement} (\S\paperref{subsubsec:dynamic_security}, \S\paperref{subsec:security}, \S\paperref{subsec:overhead})} \\
		Pointer check & E & Tests nullable pointers before use, and keeps stack and map-value accesses within the frame and the map's value size. \\
		Helper validation & E & Checks the arguments and the result of each helper call against the helper's prototype. \\
		Return range & E & Checks that the program returns a value that its program type and attach type allow. \\
		Execution budget & E & Counts executed instructions and stops the run at a limit; the count can be shared along a chain of tail calls. \\
		Division check & E & Stops a division or remainder whose divisor is zero. \\
		Stack sanitizer & E & Stops a read of a stack byte that no path of the function has written; a testing tool. \\
		\midrule
		\multicolumn{3}{@{}l}{\emph{Every program}} \\
		Optimizations & P & Constant propagation, $\varphi$ simplification, zero-extension elimination, signed-division lowering, and dead-code elimination; with the eight re-encodings, they form the default pipeline. \\
		\texttt{throw} lowering & P & Turns \texttt{throw} into the release of held resources and a return of the configured value, so that it works on kernels without exceptions. \\
		\bottomrule
	\end{tabular}
	\caption{The \sys passes that the paper uses, grouped by use case, with the
		contract that each keeps (Section~\paperref{sec:overview}).}
	\label{tab:supp-passes}
\end{table*}

\autoref{tab:supp-passes} lists every pass that the paper uses, with the
contract that it keeps (Section~\paperref{sec:overview}) and a one-sentence
description; Table~\paperref{tab:passes} shows a selection.

\section{Implementation Details}
\label{sec:supp-impl}

This section expands Section~\paperref{sec:implement}.

\boldhdr{Lifting and code generation}
Each function is lifted, optimized, and compiled on its own, and the functions
are then linked again with their BTF records remapped, which supports
bpf-to-bpf calls and callbacks. The lifter builds pruned SSA~\cite{cytron1991ssa} without recursion. Code
generation emits only instructions of the target's ISA version and colors
registers greedily, spilling and retrying on failure and preferring each
value's original register.

\boldhdr{Frame layout}
Slots that passes create and the allocator's spills must not overlap the
program's own stack. Shifting the program's frame would require rewriting every
pointer derived from \texttt{r10}, including pointers the program passes to
helpers. \sys instead leaves the frame in place and uses stack provenance to
compute its extent: the deepest access through a frame-derived pointer, the
extent of each frame pointer passed to a helper as a memory argument, and the
whole stack if a frame pointer escapes or has an unknown offset. Slots and
spills go below this extent, spills with disjoint live ranges share space, and
compilation fails cleanly if the frame would exceed 512 bytes.

\section{Pass Sizes}
\label{sec:supp-loc}

\begin{table}[htbp]
	\footnotesize
	\centering
	\setlength{\tabcolsep}{3pt}
	\begin{tabular}{@{}lrlr@{}}
		\toprule
		\textbf{Pass} & \textbf{LoC} & \textbf{Pass} & \textbf{LoC} \\
		\midrule
		\texttt{heap\_asan}           & 1,200 & \texttt{helper\_check} (+table) & 332 (+181) \\
		\texttt{arena\_lower}         & 870   & \texttt{clamp}                  & 255 \\
		\texttt{stack\_promote}       & 595   & \texttt{ret\_range}             & 192 \\
		stack sanitizer (\texttt{msan}) & 565 & \texttt{divmod\_range}          & 176 \\
		\texttt{edge\_eq} and 2 more  & 495   & \texttt{flip}                   & 107 \\
		\texttt{pointer\_check}       & 482   & \texttt{loop\_counter}          & 66 \\
		execution budget              & 457   & \texttt{dce}                    & 62 \\
		\texttt{forget}               & 352   & \texttt{zext\_args}             & 51 \\
		\bottomrule
	\end{tabular}
	\caption{Lines of Rust per pass, without tests and comments.}
	\label{tab:usage_effort}
\end{table}

\autoref{tab:usage_effort} gives the size of the passes that the paper uses.

\section{Additional Evaluation Tables}
\label{sec:supp-eval}

Paper Section~\paperref{subsec:eval_cost} reports the numbers of
\autoref{tab:costkernels} and \autoref{tab:tracexec} in text; the tables
collect them.

\begin{table}[htbp]
	\footnotesize
	\centering
	\setlength{\tabcolsep}{3pt}
	\begin{tabular}{@{}lrrr@{}}
		\toprule
		 & \textbf{6.6.163} & \textbf{6.12.120} & \textbf{6.18.66} \\
		\midrule
		BCF, median of top 100 (insns)          & 54,545 & 50,699 & 438,736 \\
		\texttt{tracexec}: too complex (of 300) & 112    & 56     & 120 \\
		\bottomrule
	\end{tabular}
	\caption{Verification cost of identical objects on three long-term
		kernels: processed instructions of each kernel's 100 most expensive
		BCF programs, and \texttt{tracexec} programs rejected for complexity.}
	\label{tab:costkernels}
\end{table}

\begin{table}[htbp]
	\footnotesize
	\centering
	\setlength{\tabcolsep}{3pt}
	\begin{tabular}{@{}lrl@{}}
		\toprule
		\textbf{Breakage} & \textbf{Rejected} & \textbf{After search} \\
		\midrule
		6.6.66 backport~\cite{tracexec55}       & 15 & 15 load, 6,020--179,292 \\
		6.6.163                                 & 13 & 13 load, 3,884--50,525 \\
		clang 20/21, 6.12~\cite{tracexec105}    &  7 & 7 load, 2,964--4,275 \\
		6.12$\rightarrow$6.18, release          & 32 & 32 load, 3,000--5,200 \\
		\bottomrule
	\end{tabular}
	\caption{\texttt{tracexec} programs rejected for complexity, and their
		processed instructions after the search loop.}
	\label{tab:tracexec}
\end{table}

\end{appendices}

\end{document}